\documentclass[aps,prd,reprint,superscriptaddress,nofootinbib]{revtex4-2}
\usepackage{amsmath,amssymb}
\usepackage{placeins}
\usepackage{array}
\usepackage{caption}
\usepackage{graphicx}
\usepackage{float}
\usepackage[colorlinks=true,linkcolor=blue,citecolor=blue,urlcolor=blue]{hyperref}

\begin{document}

\title{The quantum geometry trace and the CMB imprint of the bounce \\ in loop quantum cosmology}

\author{Mah Noor Jamil}
\author{Parampreet Singh}
\affiliation{Department of Physics and Astronomy, Louisiana State University, Baton Rouge, Louisiana 70803, USA}

\begin{abstract}
In loop quantum cosmology, the dressed metric and hybrid prescriptions
for cosmological perturbations give different effective masses on the
same bouncing background. We show that this difference is proportional to the trace of an effective quantum geometry fluid. We vary the weight of the
trace term in the perturbation masses through a coupling $\alpha$, which is zero for the 
hybrid prescription and unity for the dressed metric
prescription. Although the intermediate masses lie between the endpoint masses,
the primordial spectra obtained with fourth order adiabatic initial
conditions need not lie between the endpoint spectra. Some intermediate couplings give substantially less primordial
power than either endpoint in the far infrared. We also find 
less power over parts of the transition to scale invariance,
a range that includes wavelengths probed by the lowest cosmic microwave background (CMB)
multipoles. Among the couplings tested, half or quarter coupling
gives the smallest temperature quadrupole sourced by scalar
perturbations, depending on the duration of inflation. In a
comparison with the pivot and incoming mode data held fixed,
half coupling gives more than an order of magnitude less quadrupole power than either endpoint. These results motivate an independent quantization of perturbations beyond the dressed metric and hybrid prescriptions to determine whether an intermediate trace coupling arises and what imprint it leaves on the lowest CMB multipoles.

\end{abstract}

\maketitle

\section{Introduction}\label{sec:intro}
Inflation accounts for the observed near scale invariance of the
scalar spectrum \cite{Guth:1980zm,Linde:1981mu,Bardeen:1983qw}, but
its success in describing the perturbations does not establish that
the classical spacetime can be extended to arbitrarily early times
\cite{Borde:2001nh}. In loop quantum cosmology (LQC), the underlying
dynamics of the homogeneous geometry is governed by a quantum
difference equation. In the spatially flat model the quantum
evolution continues through the regime in which the classical
solution is singular, and a bounce connects a contracting branch
to an expanding one on which inflation can take place
\cite{Ashtekar:2006rx,Ashtekar:2006uz,Ashtekar:2006wn}. For a spatially flat universe with a massless scalar field, the
exactly soluble formulation of LQC shows that the quantum bounce
is generic and that the matter density has an absolute upper bound \cite{Ashtekar:2007em}. 
For sharply
peaked states, this evolution can be described by an effective
spacetime with a bounce at finite density \cite{Ashtekar:2011ni}. 
Numerical solutions of the quantum difference equation show that
the effective trajectory follows the quantum expectation values
closely, including through the bounce \cite{DienerGuptSingh2014}. This effective spacetime description has been extensively used to explore various phenomenological implications of quantum geometry in the early universe and propagation of cosmological perturbations (see \cite{Li2023} for a review). 

Several approaches have been developed to study cosmological perturbations in LQC (for recent reviews see ~\cite{AgulloSingh:2017LQC,AgulloWangWilsonEwing:2023LQC}).\footnote{See
also Refs.~\cite{TsujikawaSinghMaartens:2004,
BojowaldEtAl:2006HamiltonianPerturbations,MagueijoSingh:2007Thermal,
DaporLewandowskiPuchta:2013QFT} for examples of earlier treatments.} These include the deformed algebra approach \cite{BojowaldEtAl:2008AnomalyFreedom,CailleteauEtAl:2012Consistency,
CailleteauEtAl:2012AnomalyFree}, the separate universe approach \cite{WilsonEwing:2017TestingLQC}, the hybrid approach ~\cite{Fernandez-Mendez:2013jqa,Gomar:2014faa,Gomar:2015oea,
ElizagaNavascuesEtAl:2018HybridVacuum}, and the dressed metric
approach~\cite{Agullo:2012sh,Agullo:2012fc,Agullo:2013ai}. Here we focus on the latter two, both of which use loop quantization for the homogeneous degrees of freedom
and a Fock representation for the perturbations. The hybrid approach treats
the background and perturbations as a constrained canonical system. In the dressed
metric approach the perturbations propagate on a metric determined
by the state of the homogeneous geometry. Furthermore, the hybrid prescription uses the classical relation between the Ricci scalar and the inflaton density and pressure to rewrite the curvature term in the mass before including quantum modifications. On the other hand, the dressed metric prescription computes this term from the Ricci scalar of the effective spacetime. The two approaches give different masses for scalar and tensor modes even on the same effective spacetime background \cite{Li:2022evi}. In the tensor sector, the dressed metric mass is determined by the conformal acceleration of the scale factor, whereas the hybrid mass is expressed in terms of the density and pressure of the inflaton.
Additionally, due to quantization ambiguities, quantum corrections to classical terms enter the two mass expressions differently. The
difference is most pronounced near the bounce, where quantum geometry effects are strongest. 

We show that the difference between the two masses is proportional to the trace of an effective quantum geometry fluid. The density and pressure of this fluid are fixed by the effective background solution. We can thus write the quantum corrections as a source in the homogeneous equations, with the
inflaton still the only matter field. In this form of the background
equations, the Ricci scalar depends on the traces of both the
inflaton and the quantum geometry fluid. Both traces therefore
enter the dressed metric tensor mass through the Ricci scalar.
The hybrid tensor mass is evaluated on the same effective
background, but it contains only the inflaton trace explicitly.
For scalar perturbations, both masses also contain a term that
depends on the inflaton potential. This term is the same in both
prescriptions and cancels upon subtraction, leaving the same
mass difference as for tensor perturbations.

Irrespective of the difference in effective masses, both prescriptions can produce large amplification even when the modes are initialized using the fourth order adiabatic prescription.
The prescription fixes the mode and its derivative on the contracting branch, but does not automatically ensure that the evolution of the perturbations through the bounce remains adiabatic. The gradient term dominates at
sufficiently large wavenumbers, whereas at longer wavelengths the
rapid change in the mode frequency can mix positive and negative
frequency components whose relative phase affects the power at the
end of inflation. A pertinent question is whether this amplification
can be reduced without changing the bouncing background.

We address this question by varying the weight $\alpha$ of the
explicit quantum geometry trace term in the effective masses, with
$\alpha=0$ giving the hybrid mass and $\alpha=1$ the dressed metric
mass. We refer to $\alpha = 0$ and $\alpha = 1$ as the end points in the manuscript. We emphasize that the intermediate masses define
a phenomenological comparison on the same background, with the
common scalar potential term held fixed, rather than a new
quantization of the perturbations. Although the intermediate
masses are found to lie between the endpoint masses at each instant, their corresponding primordial power need not remain between the spectra evaluated for the two extremes of $\alpha$.

In the far infrared regime, 
we first hold the incoming mode and its derivative fixed at $\alpha = 1$ and then we divide the final mode function by the dressed
metric mode function evolved from the same data. We show that the coupling at
which the real part of this ratio changes sign depends more
strongly on wavenumber for scalars than for tensors.
However, the primordial power spectra need not be minimized at those couplings, due to the imaginary part of the mode still being non-zero. Thus, our next step involves the computation of the scalar and tensor power spectra, in which we apply the same fourth order adiabatic
prescription to each mass separately. We find that at the longest wavelengths
shown, the power at the selected coupling in each sector is far below
both endpoint spectra.

These far infrared wavelengths are too long to contribute
appreciably to the CMB, but the lowest multipoles can probe the
transition to scale invariance at shorter wavelengths. The range
of affected wavelengths accessible to the CMB narrows as a longer
period of inflation stretches more of them beyond observable
scales today. We find that $\alpha \approx 1/2$
lowers the upper envelope of the
scalar spectrum over much of the amplified band, while both $\alpha \approx 1/4$ and $\alpha \approx 1/2$ 
give significant reduction in power in the transition to scale invariance. 
To see how much of this difference survives in the angular spectra as the duration of inflation changes, we sample backgrounds with inflationary e-folds that fall between 63 and 65 e-folds. It turns out that at each sampled duration either quarter or half coupling gives the smallest
temperature quadrupole among the couplings considered, although
the smallest total lensed $BB$ quadrupole need not occur at the
same coupling.

At $N_e=63$, where the endpoint temperature quadrupoles show their
largest excess over the reference, we repeat the comparison using
the pivot, incoming mode and mode derivative from the half coupling
run for every value of $\alpha$. The temperature quadrupole at half
coupling remains above the reference, but it is more than an order
of magnitude smaller than at either endpoint. For this background
and these incoming data, changing only the trace contribution to
the scalar mass is sufficient to reduce the temperature quadrupole. Although the quarter and half couplings reported in this manuscript are approximate values, we have shown that one can suppress the power for both scalar and tensor modes with the same homogeneous background, just by varying the contribution coming from the quantum gravity fluid. This opens the doors to better understand cosmological perturbations in the context of LQC.

The paper is organized as follows. In Sec. \ref{sec:background}
we give the effective background equations and summarize the dressed metric and hybrid prescriptions for cosmological perturbations. This is followed by a derivation of the quantum geometry trace identity, which will be used to construct the family of masses. In Sec.~\ref{sec:primordial} we compute the primordial scalar and tensor power spectra and examine the far infrared response at fixed incoming data.
In Sec.~\ref{sec:angularpowerspectra} we estimate the observable window and compare the angular spectra, including a comparison with fixed pivot and incoming mode data. We discuss the implications and limitations in Sec.~\ref{sec:discussion}. We work in units in which $\hbar=c=1$ and denote $8\pi G$ by $\kappa$.

\section{Effective dynamics and coupling of cosmological perturbations to quantum geometry}
\label{sec:background}
In this section, we begin with a recall of effective background dynamics in standard LQC. On this background the dressed metric and hybrid prescriptions give different perturbation masses. We first specify the background equations and the two prescriptions. We then show that the mass difference comes from the trace of an effective quantum geometry fluid. Finally, we vary the coefficient of this
trace with a fixed background and compare the resulting masses near the bounce.

\subsection{Effective background dynamics in standard LQC}

We consider a spatially flat Friedmann--Lema\^{i}tre--Robertson--Walker spacetime with a minimally coupled scalar field. The quantum dynamics of the flat model with a massless scalar was studied in Refs.~\cite{Ashtekar:2006rx,Ashtekar:2006uz}. In this model the classical evolution toward a singularity is replaced by a bounce which connects a contracting universe to an expanding one. We use the improved dynamics prescription of Ref.~\cite{Ashtekar:2006wn}, in which the critical density at the bounce does not depend on the choice of fiducial cell. The improved quantization has also been demonstrated to resolve all strong curvature singularities in various cosmological and anisotropic spacetimes \cite{Singh:2009mz, Singh:2010qa, Saini:2016vgo, Saini:2017ipg, Saini:2017ggt}.  Our analysis, as other works, assumed the validity of the effective spacetime description in LQC. The use of an effective trajectory through the bounce is supported by numerical studies of sharply peaked states \cite{DienerGuptSingh2014}.

We fix the lapse to unity so that a dot denotes a
derivative with respect to proper time $t$. We set the coordinate
volume of the fiducial cell to unity and write its physical volume as $v=a^3$. The phase space variables are $(b,v;\phi,p_\phi)$, with
\begin{equation}
 \{b,v\}=\frac{\kappa\gamma}{2},
\qquad
\{\phi,p_\phi\}=1 ,
\end{equation}
where $\gamma$ is the Barbero--Immirzi parameter. Its value is set to $\gamma \approx 0.2375$ following results of black hole thermodynamics in LQC. Classically,
$b=\gamma H$ on a solution of the Hamilton equations. Here $H$ denotes the Hubble parameter. This relation is modified when the gravitational part of the constraint has quantum modifications.

In standard LQC the Euclidean and Lorentzian terms of the
gravitational constraint are combined before quantization using
their proportionality in the spatially-flat isotropic model. The resulting
effective constraint is
\begin{equation}
{\cal H}_{\rm LQC} =-\frac{3v}{\kappa\gamma^2\lambda^2}\sin^2(\lambda b)
+\frac{p_\phi^2}{2v}+vW(\phi)\simeq 0 ,
\label{eq:lqcconstraint}
\end{equation}
Here $\lambda^2=4\sqrt{3}\pi\gamma\ell_{\rm Pl}^2$ is the area gap and $W(\phi)$ is the scalar potential, chosen to be the Starobinsky potential.

The matter energy density and pressure in LQC are
\begin{equation}
    \rho=\frac{p_\phi^2}{2v^2}+W(\phi),\qquad
    P=\frac{p_\phi^2}{2v^2}-W(\phi).
    \label{eq:lqc-matter}
\end{equation}
Setting the effective Hamiltonian constraint to zero gives
\begin{equation}
    \sin^2(\lambda b)=\frac{\rho}{\rho_c},
    \qquad
    \rho_c=\frac{3}{\kappa\gamma^2\lambda^2}.
    \label{eq:lqc-density-constraint}
\end{equation}
The Hamilton equations on the constraint surface are
\begin{align}
    \dot v &=\frac{3v}{2\gamma\lambda}\sin(2\lambda b),
    &\dot b &=-\frac{\kappa\gamma}{2}(\rho+P),\\
    \dot\phi &=\frac{p_\phi}{v},
    &\dot p_\phi &=-vW_{,\phi}.
    \label{eq:lqc-hamilton-equations}
\end{align}
In particular, the Hubble rate $H=\dot v/(3v)$ becomes equal to $\sin(2\lambda b)/(2\gamma\lambda)$.
Taking the square of this expression and using
Eq.~\eqref{eq:lqc-density-constraint} gives the effective Friedmann equation:
\begin{align}
H^2 &=\frac{\kappa}{3}\rho
\left(1-\frac{\rho}{\rho_c}\right),
\nonumber\\
\dot H &=-\frac{\kappa}{2}(\rho+P)
\left(1-2\frac{\rho}{\rho_c}\right).
\label{eq:effectiveFR}
\end{align}
Here $\dot H$ is obtained using the Raychaudhuri equation obtained from the Hamilton's equation for $b$. The Hamilton's equations for matter fields result in
\begin{equation}
\ddot\phi+3H\dot\phi+W_{,\phi}=0,
\end{equation}
which is equivalent to the continuity equation
\begin{equation}
\dot\rho=-3H(\rho+P).
\label{eq:lqc-continuity}
\end{equation}

For the initial data used below, the bounce occurs at
$\lambda b_B=\pi/2$ and $\rho_B=\rho_c$. The scalar momentum does not vanish, so $\dot H_B=\kappa(\rho_c+P_B)/2>0$. The vanishing of the Hubble rate at the bounce should not be confused with the low density limit: at the bounce, $H$ vanishes because the classical and quantum terms in the Friedmann equation cancel; away from the bounce, at low density both the Friedmann and Raychaudhuri equations approach their classical forms. For $\rho+P>0$, Eq.~(7) gives $\dot H>0$ whenever
$\rho>\rho_c/2$. This phase of superinflation is a consequence
of the quadratic density correction to the Friedmann equation \cite{Singh:2006sg}.

For the backgrounds considered in this work, the inflaton kinetic energy dominates near the bounce. As a result, the potential contributes only a small fraction of energy density in the bounce regime. This approximation is helpful to interpret the perturbation masses at the bounce while retaining the full Starobinsky potential in the numerical evolution \cite{Bonga:2015xna,Jamil:2026lgt}.
 At each
inflationary duration, the background is held fixed as we
vary the perturbation mass.

\subsection{Dressed metric and hybrid perturbations}

Both the dressed metric and hybrid approaches use loop
quantization for the homogeneous geometry and a Fock
representation for the perturbations. They differ in the way the
equations for the perturbations are obtained. In the dressed
metric approach, the homogeneous geometry is quantized first.
Then, using the test field approximation, the perturbations propagate
on a dressed metric whose coefficients are constructed from
expectation values of background operators
\cite{Agullo:2012sh,Agullo:2012fc,Agullo:2013ai}.  Here we also use the effective approximation
in which the mode equations are evaluated on an effective
background trajectory. For applications of this \textcolor{blue}{scheme} to primordial spectra in different LQC models, see Ref.~\cite{Li:2019qzr}.

In the hybrid approach, the homogeneous and inhomogeneous
variables are treated together as a constrained canonical system.
The Hamiltonian is truncated at second order in the perturbations.
A canonical description in terms of gauge invariant variables
allows the physical modes to be separated from the linear
constraints. The homogeneous variables and the physical
perturbations are then quantized in different representations
\cite{Fernandez-Mendez:2013jqa,Gomar:2014faa,Gomar:2015oea}.
For scalar and tensor spectra obtained in this approach, see
Refs.~\cite{MartindeBlas:2016qqj,BenitezMartinez:2016ioj,Li:2020mfi}.
We use the effective mode equations in both approaches on the
same homogeneous trajectory and neglect the backreaction of the
perturbations on that trajectory.

Let $\mathrm d\eta=\mathrm dt/a$ wherein $\eta$ is the conformal time, and primes indicate derivatives with respect to $\eta$. For a comoving wavenumber $k$, the canonical
modes obey
\begin{equation}
    u_k^{(X)\prime\prime}
    +\left[k^2+s^{(X)}\right]u_k^{(X)}=0,
    \qquad X=S,T .
    \label{eq:mode}
\end{equation}
Here $S$ and $T$ denote scalar and tensor modes respectively.
The tensor equation is the same for both polarizations.

The dressed metric tensor mass is computed from the conformal
time derivatives of the scale factor, while the hybrid tensor mass
is expressed in terms of the inflaton density and pressure on
the same effective trajectory
\cite{BenitezMartinez:2016ioj,Li:2022evi,MenaMarugan:2024tensor}.
The two masses are
\begin{align}
    s^{(T)}_{\text{DM}}
    &=-\frac{a''}{a}=-a^2(2H^2+\dot H),
    \label{eq:tensor-dressed}\\
    s^{(T)}_{\text{HY}}
    &=-\frac{\kappa a^2}{6}(\rho-3P).
    \label{eq:tensor-hybrid}
\end{align}
On a classical Friedmann trajectory,
$2H^2+\dot H=\kappa(\rho-3P)/6$, so the two expressions agree.
The hybrid result comes from a phase space expression obtained
using the classical background equations before polymerization.
The dressed metric result instead uses the acceleration computed
from the effective Hamiltonian. These procedures give different
masses on the same effective trajectory \cite{Li:2022evi}.

For scalar modes, there is an additional contribution
$\mathfrak U$ from the inflaton and its coupling to the metric.
In the dressed metric prescription used here, the scalar mass is
\begin{equation}
    s^{(S)}_{\text{DM}}=-\frac{a''}{a}+\mathfrak U .
    \label{eq:scalar-dressed}
\end{equation}
Let $p_a$ be the momentum conjugate to the scale factor in the
classical theory, as is obtained in the dressed metric approach. In the numerical calculation we use
\begin{equation}
\begin{aligned}
    \mathfrak U={}&a^2 W_{,\phi\phi}
    +\frac{3\kappa p_\phi^2}{a^4}
    -\frac{18p_\phi^4}{a^6}\,\widehat{p_a^{-2}}\\
    &-12a p_\phi W_{,\phi}\,\widehat{p_a^{-1}},
\end{aligned}
    \label{eq:scalar-potential-phase-space}
\end{equation}
with
\begin{equation}
\begin{aligned}
    \widehat{p_a^{-1}}
    &\rightarrow-\frac{\kappa\gamma\lambda}{6a^2}
       \frac{\cos(\lambda b)}{\sin(\lambda b)},\\
    \widehat{p_a^{-2}}
    &\rightarrow \frac{\kappa^2\gamma^2\lambda^2}{36a^4\sin^2(\lambda b)} .
\end{aligned}
    \label{eq:scalar-inverse-momenta}
\end{equation}
Note that the hats denote effective replacements, not operators acting
on the mode functions. In particular, $\widehat{p_a^{-2}}$
is prescribed separately and is not obtained by squaring
$\widehat{p_a^{-1}}$ \cite{Li:2022evi}.

Using the constraint \eqref{eq:lqc-density-constraint}
and $H=\sin(2\lambda b)/(2\gamma\lambda)$, we can write these
replacements on the effective constraint surface as
\begin{equation*}
    \widehat{p_a^{-1}}\rightarrow-\frac{H}{2a^2\rho},
    \qquad
    \widehat{p_a^{-2}}\rightarrow \frac{\kappa}{12a^4\rho}.
\end{equation*}
We substitute these expressions and $p_\phi=a^3\dot\phi$ into
Eq.~\eqref{eq:scalar-potential-phase-space}. In $\mathfrak U/a^2$,
the terms quadratic and quartic in $p_\phi$ then combine as
\begin{equation*}
    3\kappa\dot\phi^2-\frac{3\kappa\dot\phi^4}{2\rho}
    =\frac{3\kappa\dot\phi^2 W(\phi)}{\rho},
\end{equation*}
where we have used $\rho=\dot\phi^2/2+W(\phi)$. The full
expression on the effective trajectory is
\begin{equation}
    \mathfrak U=a^2\left[
        W_{,\phi\phi}
        +\frac{3\kappa\dot\phi^2 W(\phi)}{\rho}
        +\frac{6H}{\rho}\dot\phi W_{,\phi}
    \right].
    \label{eq:scalar-potential-background}
\end{equation}
At the bounce, $H=0$ and $\rho=\rho_c$. Thus the first inverse momentum replacement vanishes, while the second remains finite. The term proportional to $H$ drops out of
Eq.~\eqref{eq:scalar-potential-background}, but the other terms need not vanish.

The hybrid scalar mass starts from a different phase space
expression, which gives the following \cite{Li:2022evi}:

\begin{equation}
    s^{(S)}_{\text{HY}}
    =-\frac{\kappa a^2}{6}(\rho-3P)+\tilde{\mathfrak{U}}.
    \label{eq:scalar-hybrid}
\end{equation}
Here, $\tilde{\mathfrak U}$ is

\begin{equation}
\begin{aligned}
    \tilde{\mathfrak{U}} ={}&a^2 W_{,\phi\phi} +\frac{3\kappa p_\phi^2}{a^4} - \frac{\kappa^2 \gamma^2 p^4_{\phi}}{2a^4}\widehat{\Omega^{-2}}\\
    &+ 2\kappa \gamma a^2 p_{\phi} W_{,\phi}\hspace{0.8mm}\widehat{\Lambda}\hspace{2mm} \widehat{\Omega^{-2}},
\end{aligned}
    \label{eq:scalar-potential-phase-space-hybrid}
\end{equation}
where $\widehat{\Lambda}$ and $\widehat{\Omega}^{-2}$ are the
effective replacements for $\Omega$ and $\Omega^{-2}$, respectively.
The two replacements are prescribed separately in standard LQC ~\cite{Li:2024lqc}.
Under the hybrid approach, we have
\begin{equation}
\begin{aligned}
    \widehat{\Lambda} &\rightarrow  v\frac{\sin(2\lambda b)}{2\lambda},\\
    \widehat{\Omega^{-2}} &\rightarrow  \frac{\lambda^2}{v^2 \sin^2(\lambda b)}.
\end{aligned}
    \label{eq:scalar-inverse-momenta-hybrid}
\end{equation}
Here too, the hats indicate effective replacements rather than operators. Despite the difference in form, one can use Eq. (\ref{eq:lqc-density-constraint}) and the definition of $H$ to reduce these expressions as:
\begin{equation}
    \begin{aligned}
        \widehat{\Lambda} \rightarrow v\gamma H,
        \qquad
        \widehat{\Omega^{-2}} \rightarrow  \frac{3}{\kappa \gamma^2 v^2\rho}.
    \end{aligned}
\end{equation}

With these substitutions made, after which we express $p_\phi$ in terms of $\dot{\phi}$, we arrive at a form of $\tilde{\mathfrak U}$ that is identical to Eq. (\ref{eq:scalar-potential-background}). Thus, the same $\mathfrak U$ appears in both scalar masses and therefore
cancels when they are subtracted:
\begin{equation}
    s^{(S)}_{\text{DM}}-s^{(S)}_{\text{HY}}
    =s^{(T)}_{\text{DM}}-s^{(T)}_{\text{HY}} .
    \label{eq:scalar-tensor-mass-difference}
\end{equation}
This equality uses the scalar potential prescription specified
above. Other choices of quantization can change $\mathfrak U$
\cite{Li:2023res}. The next task is to identify the origin of this mass difference that happens to be the same for both scalar and tensor perturbations. To do this, we shall separate contributions coming from the inflaton and quantum geometry effects.
As will be shown in the next subsection, this will involve the introduction of a quantum geometry fluid.

\subsection{The quantum geometry fluid and its trace}
As discussed before, the dressed metric tensor mass is determined by the curvature of the effective spacetime, while the hybrid mass is written in terms of the inflaton density and pressure. In order to understand what accounts for the difference, we ask what density and pressure the classical Einstein's equations would require to reproduce the same effective trajectory. To answer this question, we subtract the actual inflaton density and pressure from these inferred quantities, denoting them by $\rho_{\rm QG}$ and $P_{\rm QG}$ respectively:
\begin{align}
    \rho_{\text{QG}}
    &\equiv\frac{3H^2}{\kappa}-\rho,
        \label{eq:rhoqg}\\
         P_{\text{QG}}
          &\equiv-\frac{2\dot H+3H^2}{\kappa}-P .
    \label{eq:pqg}
\end{align}
Rearranging these definitions, we can write the effective background equations in the usual Friedmann and Raychaudhuri form, with $\rho+\rho_{\rm QG}$ and $P+P_{\rm QG}$ as the total density and pressure:
\begin{align}
    H^2&=\frac{\kappa}{3}(\rho+\rho_{\text{QG}}),\nonumber\\
    \dot H&=-\frac{\kappa}{2}(\rho+P+\rho_{\text{QG}}+P_{\text{QG}}).
    \label{eq:qg-fluid-background}
\end{align}
We refer to $\rho_{\text{QG}}$ and $P_{\text{QG}}$ as the density and pressure of the quantum geometry fluid. Note that this is a rewriting of the homogeneous equations, and not a model with a second matter source. Once the effective trajectory and inflaton solutions are given, $\rho_{\text{QG}}$ and $P_{\text{QG}}$ are fixed.  We do not assign them  separate initial data or perturb them independently.

Differentiating Eq.~\eqref{eq:rhoqg} and using matter conservation gives
\begin{equation}
 \dot\rho_{\text{QG}}+3H(\rho_{\text{QG}}+P_{\text{QG}})=0 .
 \label{eq:qg-fluid-continuity}
\end{equation}
This relation follows from the definitions and supplies no additional equation of motion.

We now use the effective density and pressure to separate the inflaton and quantum geometry contributions in the dressed metric tensor mass:
\begin{equation}
    \begin{split}
        s_{\text{DM}}^{(T)}&=-a^2(2H^2+\dot H)\\
                            &=-\frac{\kappa a^2}{6}
        \left[(\rho-3P)+(\rho_{\text{QG}}-3P_{\text{QG}})\right].
    \end{split}
    \label{eq:dressed-two-traces}
\end{equation}
The first term in the brackets gives the hybrid mass in Eq.~\eqref{eq:tensor-hybrid}. Thus, it follows that
\begin{equation}
    \label{eq:qg-trace-identity}
    s_{\text{DM}}^{(T)}-s_{\text{HY}}^{(T)}=-\frac{\kappa a^2}{6}(\rho_{\text{QG}}-3P_{\text{QG}}).
\end{equation}
For the signature $(-,+,+,+)$, the matter trace is $T^\mu{}_\mu=-(\rho-3P)$. On a classical solution of the Einstein equations, the matter trace alone gives
$\mathcal R=\kappa(\rho-3P)$. On the effective LQC trajectory, $\mathcal R=6(2H^2+\dot H)$, and the difference from the classical trace relation is
\begin{equation}
    \mathcal R-\kappa(\rho-3P)
    =\kappa(\rho_{\text{QG}}-3P_{\text{QG}}).
    \label{eq:qg-ricci-residual}
\end{equation}
From here, it can be seen that the dressed metric tensor mass is $-a^2\mathcal R/6$ and therefore contains both the matter and quantum geometry contributions to the Ricci scalar. The hybrid tensor mass contains only the term proportional
to the matter trace. Its scale factor, density, and pressure are still evaluated
on the same effective LQC trajectory. Thus the hybrid mass
omits the explicit trace contribution of quantum geometry,
not the quantum corrections to the background.

The same distinction holds for scalar perturbations. For the prescriptions used here, both scalar masses contain the same additional potential term $\mathfrak{U}$. This term cancels when we subtract the hybrid mass from the dressed metric mass, thus the trace identity also gives the same difference
between the scalar masses. The term $\mathfrak{U}$ nevertheless remains in each scalar mode equation. The same change in the
trace contribution can therefore affect scalar and tensor modes differently.

It should be noted that the trace identity in Eq.~\eqref{eq:qg-trace-identity} follows
from the forms of the tensor masses in
Eqs.~\eqref{eq:tensor-dressed} and \eqref{eq:tensor-hybrid}
\cite{BenitezMartinez:2016ioj,Li:2022evi}, not from the particular density dependence of the standard LQC Friedmann equation. For a different regularization, such as mLQC-I \cite{Li:2018opr}, where the modifications to the Hamiltonian constraint are different from LQC, one can still use an effective density and pressure to describe the corrections to the homogeneous equations. This does not tell us whether the two tensor masses retain the same forms. They must be
derived in that regularization before applying the trace identity. In what follows, we use the effective background equations of standard LQC to evaluate the trace and study how varying its contribution changes the perturbation masses.

\subsection{Trace coupling on a fixed LQC background}
Substitution of Eq.~\eqref{eq:effectiveFR} into
Eqs.~\eqref{eq:rhoqg} and \eqref{eq:pqg} yields
\begin{align}
    \rho_{\text{QG}} &=-\frac{\rho^2}{\rho_c},\nonumber\\
    P_{\text{QG}}&=-\frac{\rho}{\rho_c}(\rho+2P),
    \nonumber\\
    \rho_{\text{QG}}-3P_{\text{QG}}&=2\frac{\rho}{\rho_c}(\rho+3P).
    \label{eq:qg-fluid-standard}
\end{align}
The quantum geometry density $\rho_{\rm QG}$ is negative at every nonzero inflaton density. The combination $\rho_{\rm QG}-3P_{\rm QG}$ that enters the mass difference can have either sign. With our metric signature, it is negative of the stress tensor trace. If $\rho+3P=0$ at nonzero density, the two tensor masses agree at that instant even though the Friedmann equation is still modified by the quantum gravitational correction. At the bounce, $\rho_{\rm QG}=-\rho_c$ cancels the inflaton density in the Friedmann equation, causing the Hubble rate to vanish. However, the combination that enters the tensor masses do not cancel. In the kinetic limit, $P_B=\rho_c$, so $\rho-3P=-2\rho_c$ and $\rho_{\rm QG}-3P_{\rm QG}=8\rho_c$ at the bounce. Therefore, the hybrid tensor mass becomes positive at the bounce, while the dressed metric tensor mass becomes negative.

We now vary the coefficient of the explicit quantum geometry trace in the tensor mass, while leaving the background solution unchanged, so that we may observe the effects that arise from changing the contribution of this quantum geometry fluid:
\begin{align}
    s_\alpha^{(T)}&=-\frac{\kappa a^2}{6} \left[(\rho-3P)+\alpha(\rho_{\text{QG}}-3P_{\text{QG}})\right]\nonumber\\
                &=-\frac{\kappa a^2}{6}\left[\rho-3P+ 2\alpha\frac{\rho}{\rho_c}(\rho+3P)\right].
    \label{eq:family}
\end{align}
At $\alpha=0$ we recover the hybrid mass, and at $\alpha=1$ we recover the dressed metric mass. For every intermediate value the background is unchanged. The matter trace and the
quantum geometry trace therefore have the same time dependence
in every run at a given inflationary duration. Only the
coefficient of the explicit quantum geometry trace in the
mass changes. In particular, the full quantum geometry
density still enters the Friedmann equation and cancels the
matter density at the bounce for every value of $\alpha$.

For scalar perturbations we once again retain the common potential term of Eq.~\eqref{eq:scalar-potential-background}:
\begin{equation}
    s_\alpha^{(S)}=s_\alpha^{(T)}+\mathfrak U .
    \label{eq:scalar}
\end{equation}
Thus, the same trace correction takes both scalar and tensor sectors from the hybrid to the dressed metric mass. We keep $\mathfrak U$ fixed and use a common $\alpha$ in both sectors to isolate the effect of this correction. However, this does not automatically imply a common coupling that comes from an inhomogeneous Hamiltonian constraint, because other choices of inverse momentum polymerizations that emerge from quantization ambiguities can change the scalar potential term itself \cite{Li:2023res}.

Another useful way to express the effective mass is by using a different reference mass. Let us define
\begin{equation}
    \Delta \equiv
    \frac{\kappa}{6}(\rho_{\text{QG}}-3P_{\text{QG}})
    =\frac{\kappa\,\rho(\rho+3P)}{3\rho_c}.
    \label{eq:Delta}
\end{equation}
Then
\begin{equation}
    \begin{split}
        s_\alpha^{(T)}
               &=s_{\text{HY}}^{(T)}-\alpha a^2\Delta\\
                &=-\frac{a''}{a}+(1-\alpha)a^2\Delta .
    \end{split}
    \label{eq:trace-coupling-dressed-reference}
\end{equation}
Thus, the difference in the two forms of $s^{(T)}_\alpha$ becomes evident. In the original definition presented in Eq. (\ref{eq:family}), $\alpha$ is the fraction of the trace contribution that is retained in the mass. In the second, $1-\alpha$ measures what has been removed from the dressed metric coupling. Thus, the hybrid mass has both zero explicit trace coupling, as well as the largest departure from the dressed metric mass within $0\leq\alpha\leq1$.

It is useful to distinguish the value of $\alpha$ for which the canonical tensor mass vanishes at the bounce from any value that suppresses the outgoing amplitude. At $\rho_B=\rho_c$, Eq.~\eqref{eq:family} gives
\begin{equation}
    s_{\alpha,B}^{(T)}=-\frac{\kappa a_B^2}{6}\left[\rho_c-3P_B+2\alpha(\rho_c+3P_B)\right].
    \label{eq:trace-coupling-exact-bounce}
\end{equation}
For $\rho_c+3P_B\ne0$, the mass vanishes at $\alpha=(3P_B-\rho_c)/[2(\rho_c+3P_B)]$ if this value lies in $[0,1]$. For a bounce dominated by the inflaton kinetic
energy, $P_B\simeq\rho_c$ and the mass takes the simpler form
\begin{equation}
    s_{\alpha,B}^{(T)}
    \simeq \frac{\kappa a_B^2\rho_c}{3}(1-4\alpha).
    \label{eq:trace-coupling-kinetic-bounce}
\end{equation}

\begin{figure}
    \centering
    \includegraphics[width=1.0\linewidth]{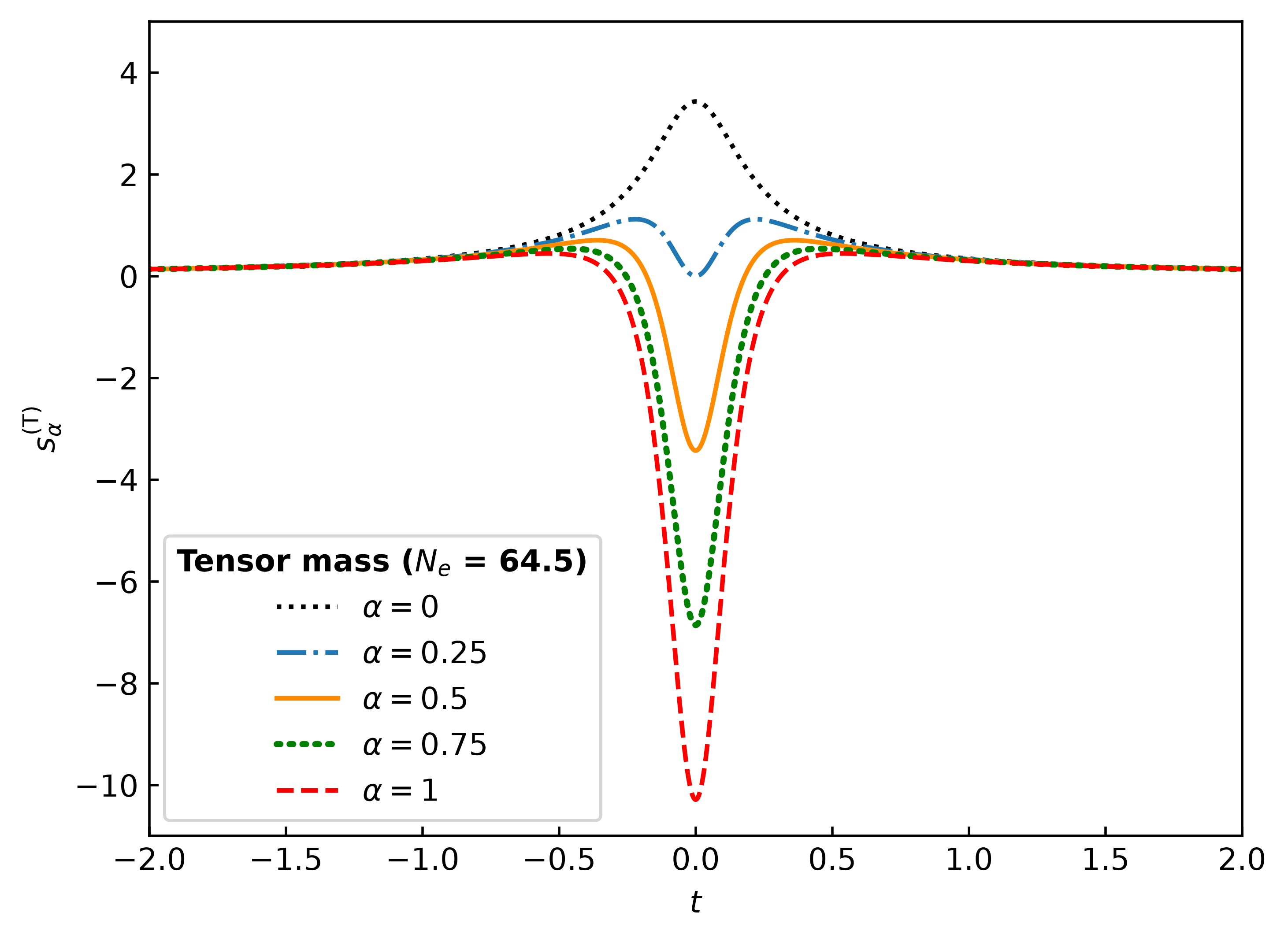}
    \captionsetup{justification=raggedright, singlelinecheck=false}
    \caption{\small Canonical tensor mass $s_\alpha^{(T)}$ near the
bounce for $N_e=64.5$ and
$\alpha=0,\,0.25,\,0.5,\,0.75,\,1$. The bounce occurs at $t=0$. Similar results were obtained for the range of efoldings $N_e = 63-65$.}
    \label{fig:effectivemass_tensor+scalar}
\end{figure}

In the kinetic limit the canonical tensor mass at the
bounce vanishes at $\alpha=1/4$. Figure~\ref{fig:effectivemass_tensor+scalar} shows that the
mass for this coupling is close to zero at the bounce on the
Starobinsky trajectory, but not throughout the interval
shown. The intermediate masses lie between the hybrid and
dressed metric masses at each time because the mass depends
linearly on $\alpha$. The scalar masses have the same ordering
across $\alpha$ at fixed time, since $\mathfrak U$ shifts all
of them by the same amount. This does not make the scalar
and tensor masses equal; as discussed in the previous subsection, in Eq.~\eqref{eq:scalar-potential-background} the term proportional to $H$ vanishes at the bounce, but the other terms may not vanish for the Starobinsky potential.

A zero of the canonical mass at the bounce does not imply a zero of the late time amplitude. For nonzero $k$, the gradient term is still present when the mass vanishes. The final amplitude depends on the evolution, not on the mass at one instant. In the next section, we evaluate the primordial power spectra for different couplings. In particular, we wish to examine whether the effective masses that lie between the two extremes give rise to power spectra that also lie between the endpoint spectra.

\section{Primordial Scalar and Tensor Power Spectra}
\label{sec:primordial}

With a better understanding of how changing the coupling affects the effective masses near the bounce, we now compute the primordial scalar and tensor spectra on fixed LQC
backgrounds as we vary the coefficient of the quantum geometry trace.
To proceed, we first apply the same fourth order adiabatic prescription to each mass and compare the resulting spectra with those of the hybrid and
dressed metric prescriptions. We then hold the incoming mode and its
derivative fixed to isolate the effect of the evolution in the far
infrared regime.

\begin{figure*}[htbp!]
    \centering
    \includegraphics[width=1.0\linewidth]{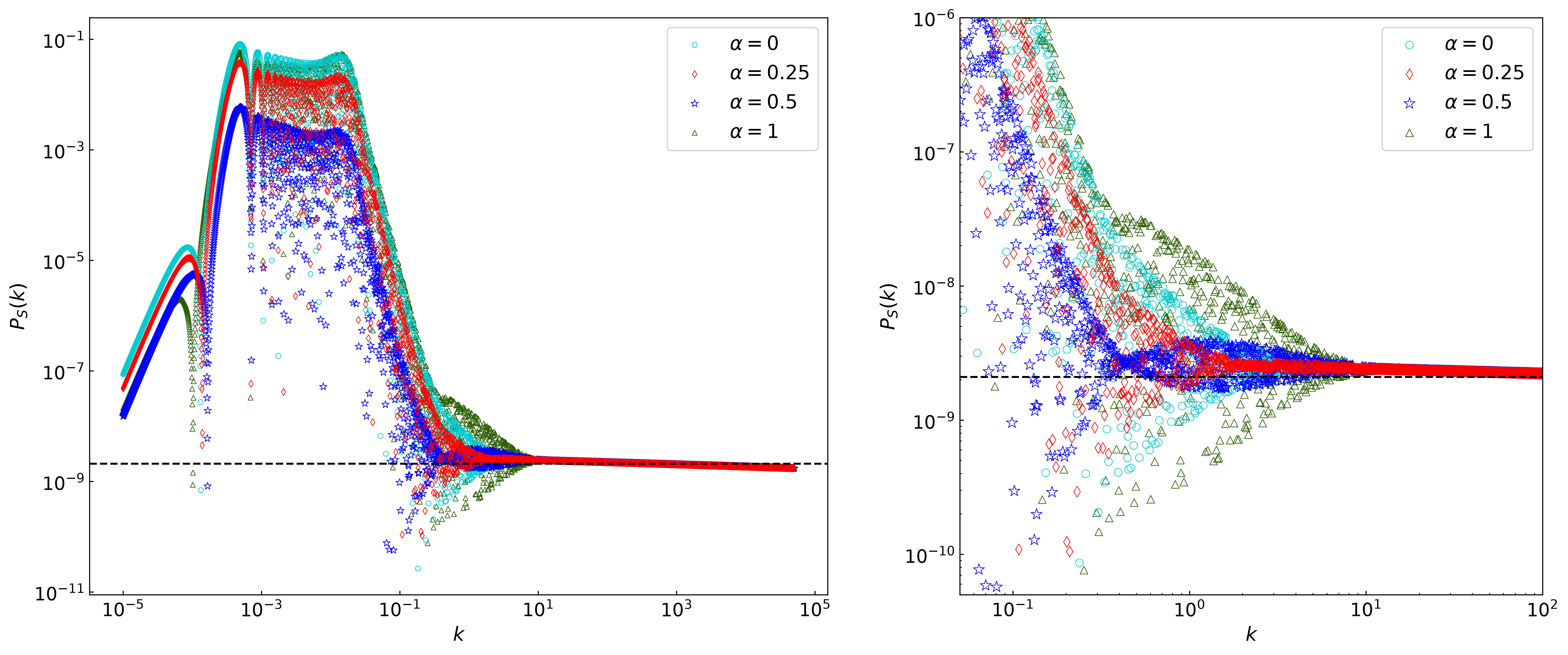}
    \captionsetup{justification=raggedright, singlelinecheck=false}
    \caption{\small Scalar power spectra obtained by applying the same fourth order adiabatic prescription separately to each mass. The plot on the left displays the full result in all three $k$ ranges (i.e. small, intermediate and large $k$ regimes) for $\alpha = 0, 0.25, 0.5$ and $1$. The plot on the right zooms in on the intermediate $k$ regime for the same four values of $\alpha$. In both plots, the number of e-foldings has been fixed at $N_e = 64.5$, by setting $\phi_B = -1.431$.}
    \label{fig:scalarPS-alpha:0,0.25,0.5,1-64.5Efoldings}
\end{figure*}

\begin{figure*}
    \centering
    \includegraphics[width=1.0\linewidth]{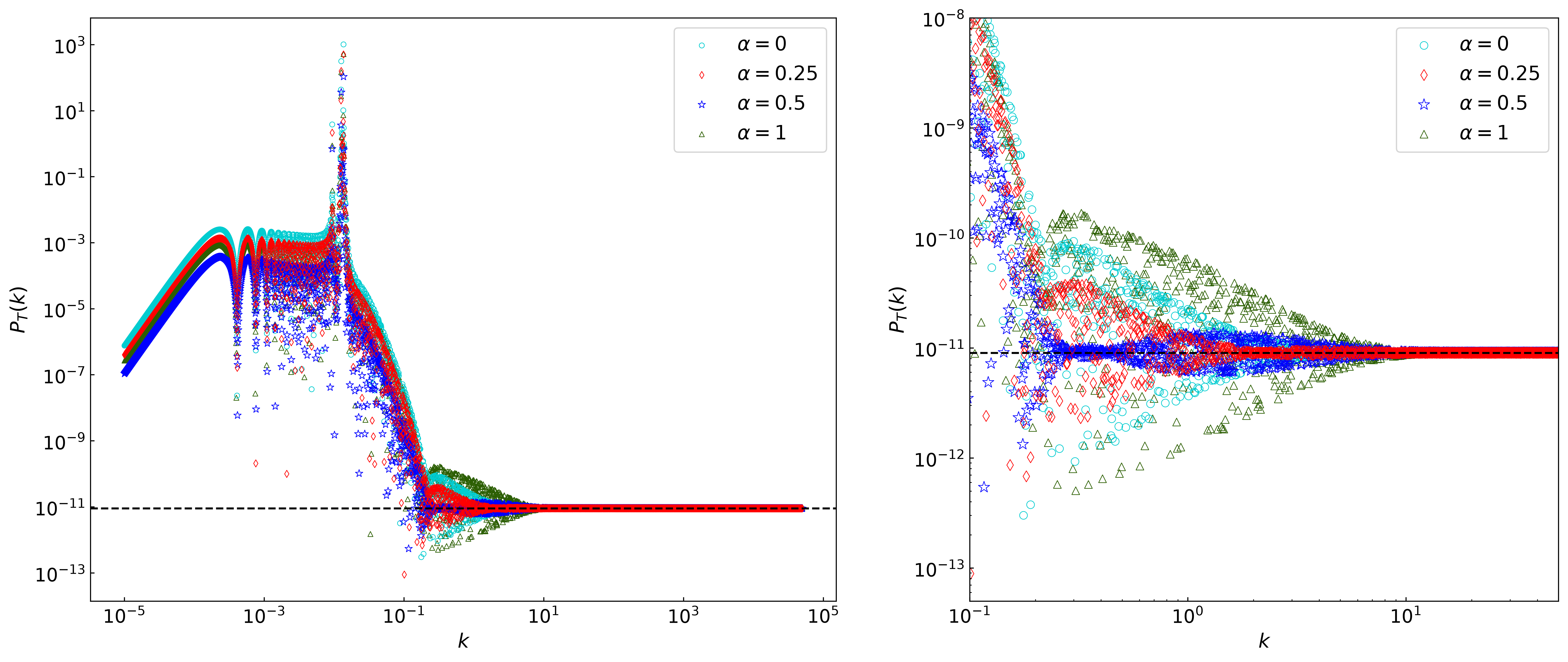}
    \captionsetup{justification=raggedright, singlelinecheck=false}
    \caption{\small Tensor power spectra obtained by applying the same fourth order adiabatic prescription separately to each mass.
 The plot on the left displays the full result in all three $k$ ranges (i.e. small, intermediate and large $k$ regimes) for $\alpha = 0, 0.25, 0.5$ and $1$. The plot on the right zooms in on the intermediate $k$ regime for the same four values of $\alpha$. In both plots, the number of e-foldings has been fixed at $N_e = 64.5$, by setting $\phi_B = -1.431$.}
    \label{fig:tensorPS-alpha:0,0.25,0.5,1-64.5Efoldings}
\end{figure*}

\subsection{Backgrounds and adiabatic initial conditions}
\label{sec:numerics}

We set $v_B=1$ and $b_B=\pi/(2\lambda)$ at the bounce and take the
positive root for $p_{\phi,B}$ from the effective Hamiltonian
constraint. We use the Starobinsky potential with inflaton mass
$m=2.7\times10^{-6}$ in Planck units. $\phi_B$ is varied in order to obtain nominal inflationary durations $N_e=63,63.5,64,64.5,$ and $65$.
Here, $N_e$ is measured using the equation $N_e=\ln[a(t_f)/a(t_i)]$, where the time duration between $t_i$ and $t_f$ measures the elapsed time between the downward and upward crossings of the equation of state $w=-1/3$ that bound inflation on the expanding branch. This count includes the inflationary evolution before slow roll,
but not the brief accelerated expansion immediately after the
bounce. At each $N_e$ we keep the background fixed as $\alpha$ varies.

We set the perturbation initial data at $t_{\mathrm{start}}=-10^6$ in Planck units, with the bounce at $t=0$. Let $\eta_0$ denote the corresponding conformal time. For each sector $X=S,T$ we construct the fourth order adiabatic frequency using the effective mass
$s_\alpha^{(X)}$,
\begin{equation}
 W_{k,\alpha}^{(4,X)}
 = \frac{\sqrt{f(s_\alpha^{(X)},k)}}
        {4\left|k^2+s_\alpha^{(X)}\right|},
 \label{eq:WKBsolution-fourthorder}
\end{equation}
where
\begin{equation}
 f(s,k)=16(k^2+s)^3+5(s')^2-4(k^2+s)s''.
 \label{eq:fourth-order-radicand}
\end{equation}
With the phase of the adiabatic mode set to zero at
$\eta_0$, the initial data are
\begin{align}
 u_{k,\alpha}^{(X)}(\eta_0)
 &=\left.\frac{1}{\sqrt{2W_{k,\alpha}^{(4,X)}}}
   \right|_{\eta_0}, \nonumber\\
 u_{k,\alpha}^{(X)\prime}(\eta_0)
 &=\left[-iW_{k,\alpha}^{(4,X)}
 -\frac{W_{k,\alpha}^{(4,X)\prime}}
        {2W_{k,\alpha}^{(4,X)}}\right]_{\eta_0}
 u_{k,\alpha}^{(X)}(\eta_0).
 \label{eq:fourth-order-mode-data}
\end{align}
These data give the usual normalized positive frequency mode when $W_{k,\alpha}^{(4,X)}$ is real, positive, and regular at the time when the state is initialized. However, it must be noted that the initial amplitude is not regular at a zero of this frequency. We use the adiabatic expression only to set the initial
data, after which the modes are evolved with the canonical mode equation through the bounce till the end of inflation.

We integrate Eq.~(10) in proper time, so that the initial derivative
in the solver is $\dot u=u'/a$. We use 3000 logarithmically spaced
wavenumbers from $10^{-5}$ to $5\times10^4$ with the normalization
$a_B=1$. At the end of inflation, at $\eta_f$, we compute the dimensionless primordial power spectra for scalars and tensors respectively:
\begin{align}
 \mathcal P_S(k)
 &=\frac{k^3}{2\pi^2}
   \left|\frac{u_{k,\alpha}^{(S)}(\eta_f)}
                {z(\eta_f)}\right|^2, \nonumber\\
 \mathcal P_T(k)
 &=\frac{4\kappa k^3}{\pi^2}
   \left|\frac{u_{k,\alpha}^{(T)}(\eta_f)}
                {a(\eta_f)}\right|^2,
 \label{eq:primordial-spectra}
\end{align}
where $z=a\dot\phi/H$ at the evaluation time, and the tensor spectrum includes both polarizations. It is important to emphasize that the initial frequency depends on $\alpha$ through the mass. Thus, using the same adiabatic prescription does not fix the initial modes themselves. The spectra in the next subsection include both this change in the initial data and the change in evolution.

\subsection{Dependence on the trace coupling}

We compare the hybrid and dressed metric spectra with those at $\alpha \approx 1/4$ and $\alpha \approx 1/2$ on the same background, applying the fourth order adiabatic initial state to each mass even though the initial mode and its derivative can differ between runs. It must be emphasized that the quarter and half couplings plotted are approximate values, chosen to demonstrate the suppression of power that can occur for different wavenumbers. The scalar and tensor
spectra are shown in Figs.~\ref{fig:scalarPS-alpha:0,0.25,0.5,1-64.5Efoldings} and~\ref{fig:tensorPS-alpha:0,0.25,0.5,1-64.5Efoldings}, respectively. The left panels show the full wavenumber range, while the right panels resolve the approach to scale invariance.

At large $k$, the spectra approach the same nearly scale invariant form. At smaller $k$, both endpoint prescriptions give a broad band of amplified oscillations. Over much of this band, the upper envelope of the scalar spectrum at half coupling lies below that at quarter coupling and below both endpoint envelopes.

The right panel of Fig.~\ref{fig:scalarPS-alpha:0,0.25,0.5,1-64.5Efoldings} shows that quarter and half coupling both give dips below the nearly scale invariant level as the spectra approach it. Although
half coupling gives lower peaks over much of the amplified band, quarter coupling gives smaller excursions about the nearly scale invariant level over parts of $1\lesssim k\lesssim10$. This transition is relevant to the lowest CMB multipoles, which we examine in Sec.~\ref{sec:angularpowerspectra}.

\begin{figure*}[tbh!]
 \centering
 \begin{minipage}[c]{0.48\textwidth}
  \centering
  \includegraphics[width=\linewidth]{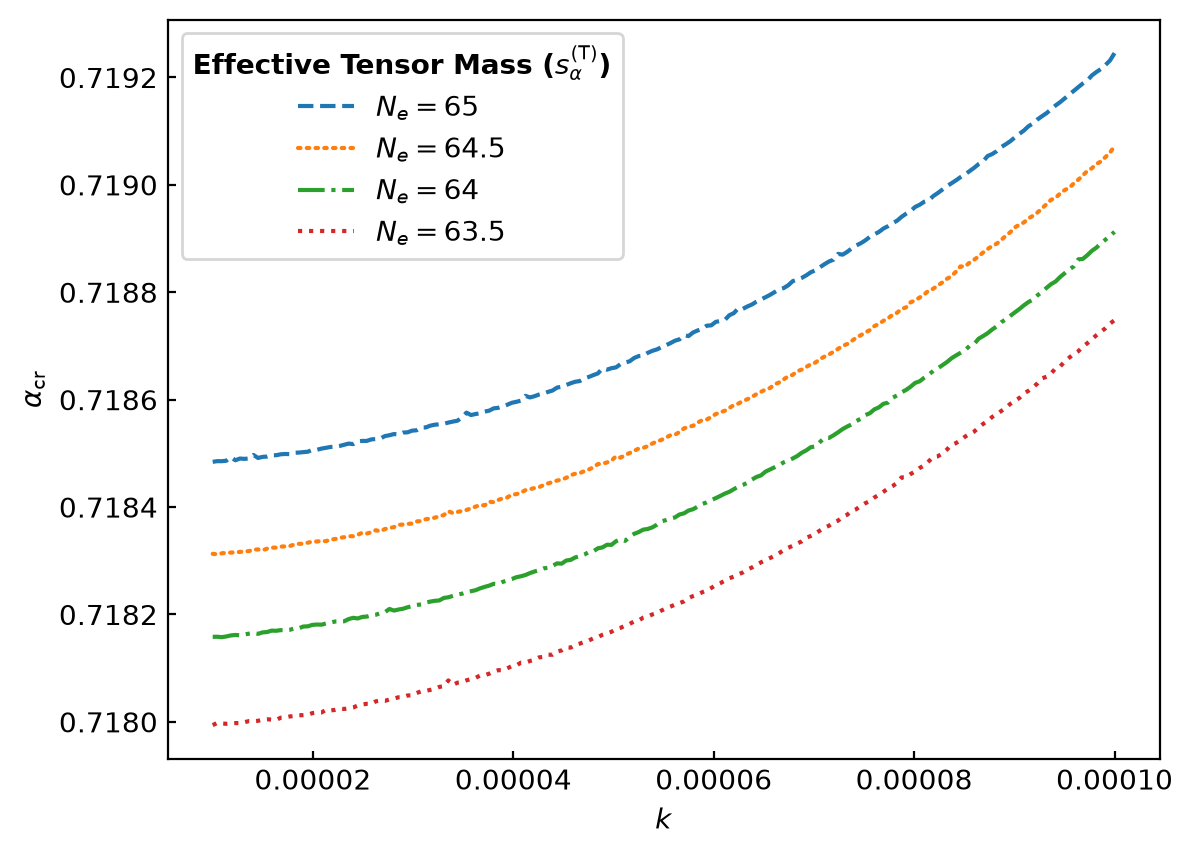}\
  (a) Tensor modes
 \end{minipage}\hfill
 \begin{minipage}[c]{0.48\textwidth}
  \centering
   \centering
  \includegraphics[width=\linewidth]{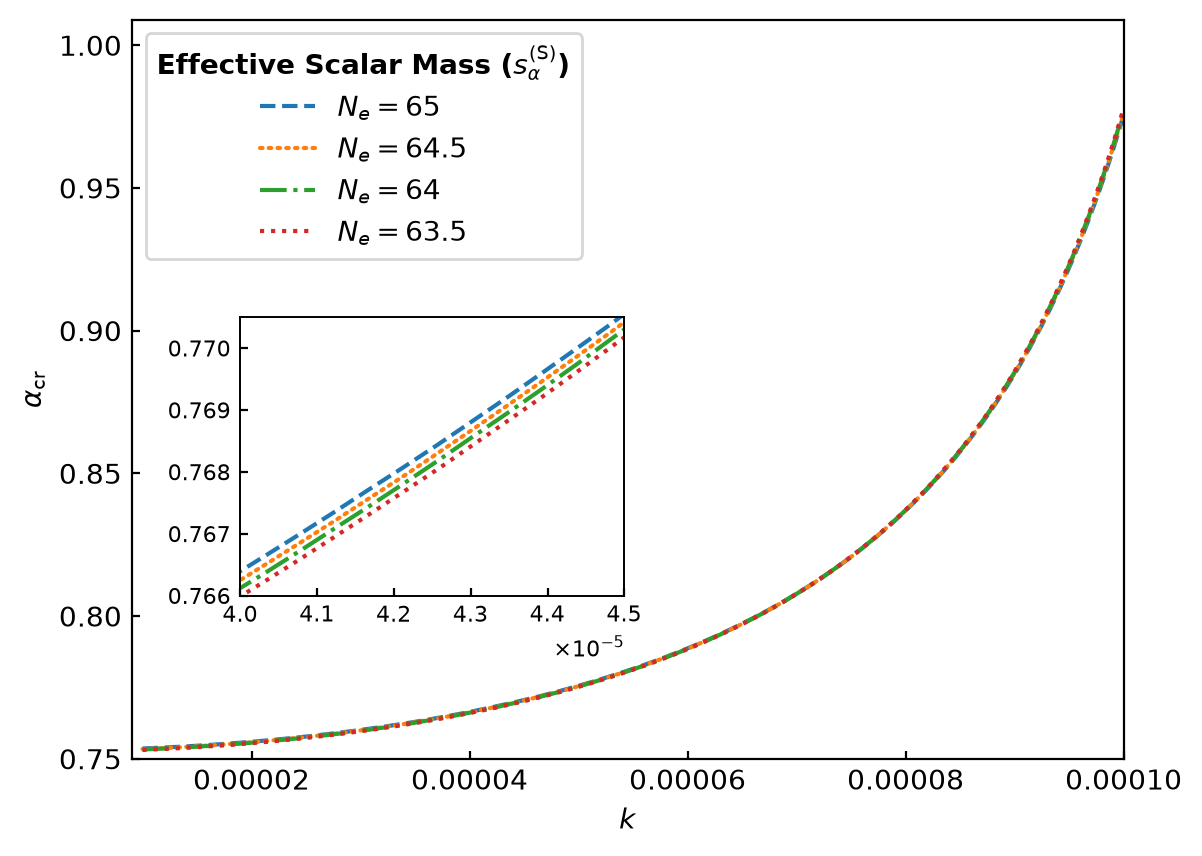}
  (b) Scalar modes
 \end{minipage}
 \captionsetup{justification=raggedright, singlelinecheck=false}
 \caption{Coupling $\alpha_{\rm{cr}}$ at which the real part
 of the late time amplitude ratio crosses zero, as a
 function of comoving wavenumber $k$. The tensor and scalar
 panels use the same zero crossing criterion for
 $N_e=63.5$, $64$, $64.5$, and $65$. The curves show the
 location of the zero crossings.}
 \label{fig:tensor-alpha-min-ir}
\end{figure*}

The tensor spectra show a different pattern. At wavenumbers of a few tenths, the spectrum at half coupling stays close to the nearly scale invariant level over a finite band, while the other curves still show pronounced peaks and troughs. At larger wavenumbers, over parts of $1\lesssim k\lesssim10$, the oscillations are smaller at quarter coupling. In both cases it is the departure from the
large-$k$ value that becomes small, not the tensor power itself.

The narrow spike in the left panel of Fig.~\ref{fig:tensorPS-alpha:0,0.25,0.5,1-64.5Efoldings} lies near a band in which the fourth order adiabatic prescription does not give
normalized tensor modes. For each coupling checked, the initial
frequency is purely imaginary between
$k=0.01263$ and $k=0.01361$, where the Wronskian condition fails.
Similar spikes have been reported in Ref.~\cite{Jamil:2026lgt}. These points were not used to compute the angular power spectra.

In the far infrared range $10^{-5}\lesssim k\lesssim10^{-4}$,
the hybrid prescription gives the largest power in both sectors on the background shown. For scalar modes, the half coupling and dressed metric spectra are close over much of this range, while the quarter coupling spectrum lies slightly below the hybrid result. On the other hand, half coupling gives lower power for tensor modes, while the quarter coupling and hybrid spectra are closer to one another. Since the adiabatic initial data also depend on the mass, these spectra do not isolate the effects of the evolution.

\begin{figure*}[tbh!]
    \centering
    \includegraphics[width=1.0\linewidth]{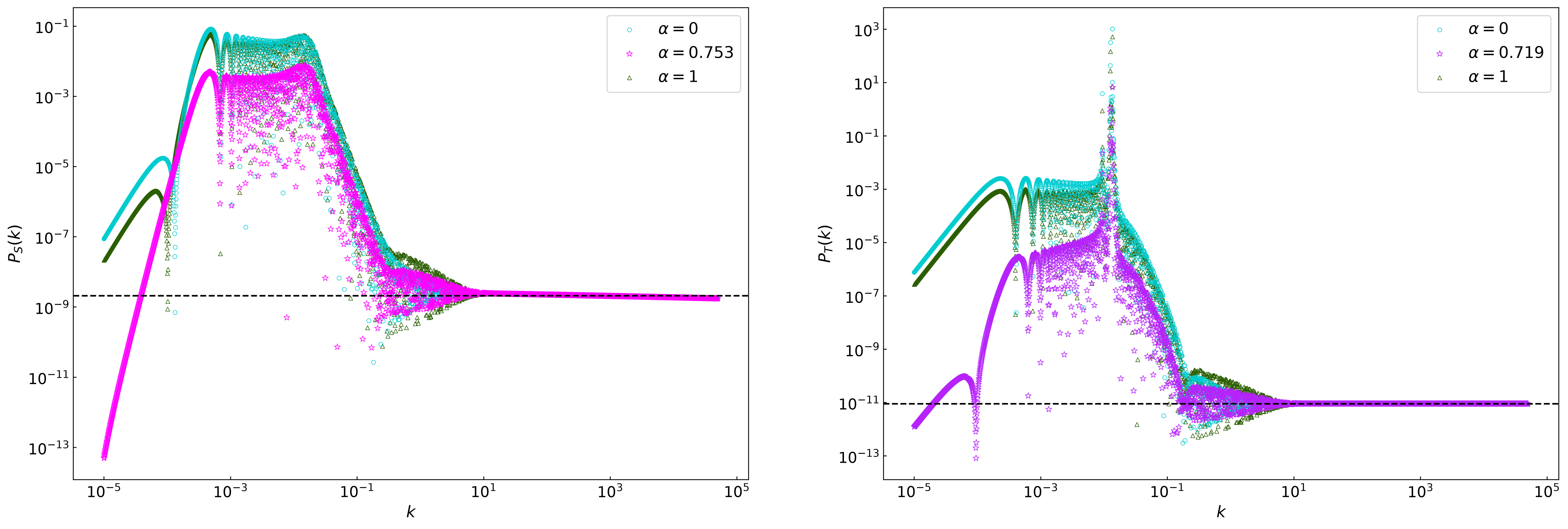}
    \captionsetup{justification=raggedright, singlelinecheck=false}
    \caption{\small Tensor and scalar power spectra obtained by applying the same fourth order adiabatic prescription separately to each mass are displayed on the right and left panels respectively for LQC. Both use the fourth order adiabatic initial state. On the left, the plot focuses on comparing the couplings $\alpha = 0, 0.753,$ and $1$, while the plot on the right compares $\alpha = 0,0.719$ and $1$. In both plots, the number of e-foldings has been fixed at $N_e = 64.5$, by setting $\phi_B = -1.431$.}
    \label{fig:tensorPS-scalarPS-alphamin}
\end{figure*}

\subsection{Far infrared response at fixed incoming data}
\label{sec:alpha}

In the preceding subsection, changing the trace coupling changed both the adiabatic initial data and subsequent evolution. To isolate the effect of the evolution in the far infrared, we hold the incoming mode and its derivative fixed and vary $\alpha$ on the same background. We consider modes with $10^{-5}\lesssim k\lesssim 10^{-4}$.

We start with tensor modes because the long wavelength limit shows directly how the trace correction can change the momentum carried by a mode through the bounce. We write the canonical mode as $u_k^{(T)}=a h_k$. On substituting this expression into Eq. (\ref{eq:mode}) the term from differentiating the scale factor $a$
twice cancels the $-a''/a$ contribution to the mass. Switching to proper time using $\mathrm d\eta=\mathrm dt/a$ and defining momentum 
$p_k=a^2h_k'=a^3\dot h_k$, the equations become 

\begin{equation}
  \dot h_k=\frac{p_k}{a^3},\qquad
  \dot p_k=-a^3\left[\frac{k^2}{a^2}
                      +(1-\alpha)\Delta\right]h_k ,
  \label{eq:ir-tensor-amplitude-momentum}
\end{equation}
where $\Delta=\kappa(\rho_{\rm QG}-3P_{\rm QG})/6$ is the trace
correction defined in Eq.\eqref{eq:Delta}. To see what the trace term does, let us first set $k=0$ in the
tensor equations, resulting in the gradient term dropping out. In the dressed metric prescription, $\alpha=1$, which leads to the trace term in the momentum equation also vanishing. Thus $p_k$ keeps its initial value through
the bounce. This does not imply that $h_k$ is constant. If the
initial momentum is nonzero, the amplitude still changes at the
rate $p_k/a^3$. For $\alpha\ne1$, the trace term remains in the momentum equation
even at $k=0$. The mode can then emerge from the bounce with a
different momentum even though it started with the same data as
the dressed metric mode. The net change in $p_k$ depends on how
the trace correction and the mode amplitude evolve through the
bounce. It cannot be inferred from the value of the canonical
mass at the bounce alone.

A change in momentum near the bounce can affect the amplitude
much later. To see this, take a time $t_+$ on the expanding branch
and suppose that $p_k$ changes little between $t_+$ and the end
of inflation at $t_f$. We can then integrate $\dot h_k=p_k/a^3$
using the momentum at $t_+$:
\begin{equation}
  h_k(t_f)\simeq h_k(t_+)+p_k(t_+)
  \int_{t_+}^{t_f}\frac{dt}{a^3(t)} .
  \label{eq:ir-tensor-late-amplitude}
\end{equation}
The first term is the amplitude already present at $t_+$. The
second is the change in amplitude after $t_+$. For a real
solution, these two terms can have opposite signs. As $\alpha$
varies, their sum can pass through zero even if neither term
is small. Such a crossing does not require the canonical mass
to vanish at the bounce. For scalars, the equation for $u_k^{(S)}/a$ contains the same trace correction and an additional term $\mathfrak U/a^2$. The scalar and tensor modes therefore need not respond to a change in $\alpha$ in the same way.

The cancellation described above can make the final amplitude of
a real mode change sign as $\alpha$ varies. To define the
corresponding sign change for complex modes, we use the dressed metric mode as a reference. We evolve the full mode equations, wherein for each background dynamics and wavenumber, we start with the same mode and derivative, fixed at $\alpha = 1$ for both scalar and tensor sectors. In particular, the common initial data are set using the fourth order adiabatic prescription at $t_{\rm start}=-10^6$ in Planck units. For the far infrared modes considered here, the initial mode value is real and its derivative is complex.

For each wavenumber, Eq.~(\ref{eq:mode}) is solved for the range of effective masses categorized by the couplings $0 \leq \alpha \leq 1$. Then, at the end of inflation we form the ratio

\begin{equation}
  \mathcal{S}_k^{(X)}(\alpha)=
  \frac{u_{k,\alpha}^{(X)}(\eta_f)}
       {u_{k,1}^{(X)}(\eta_f)},\qquad X=S,T .
  \label{eq:ir-crossing-amplitude-ratio}
\end{equation}

For each wavenumber and sector we hold the final time fixed and
vary $\alpha$ within the effective mass only, using inverse interpolation to estimate the coupling
$\alpha_{\rm cr}^{(X)}$ at which the real part of the ratio changes sign. For real data the
ratio $\mathcal{S}_k^{(X)}(\alpha)$ itself vanishes at the crossing, provided the reference
amplitude is nonzero. For normalized complex modes on the same
background, the power ratio is $|\mathcal{S}_k^{(X)}|^2$. At the crossing
it is set by the square of the imaginary part, which need not
be small. The crossing criterion therefore does not identify a
zero or, in general, a minimum of the power of a mode.

Figure~\ref{fig:tensor-alpha-min-ir} shows the crossings for
$N_e=63.5$, $64$, $64.5$, and $65$. The tensor crossing remains
close to $\alpha_{\text{cr}} \approx 0.719$ over the range shown. It moves to slightly larger
coupling as $k$ increases, and at fixed $k$ it also moves slightly
upward as $N_e$ increases. The scalar crossing depends much more
strongly on $k$. On all four backgrounds it rises from about
$\alpha_{\text{cr}} \approx 0.753$ at the smallest wavenumbers to about $\alpha_{\text{cr}} \approx 0.98$ at the upper
end of the range. 
For much smaller values of $k$ closer to $10^{-5}$, the values of $\alpha_{\text{cr}}$ get larger with increasing $N_e$, and this trend flips as the wavenumber increases. Despite this, the difference is of very small order of magnitude. Thus $\alpha_{\text{cr}} \approx 0.753$ is representative of the scalar
crossing only at the longest wavelengths shown. This difference
between scalars and tensors occurs even though we vary the same
explicit trace term in both masses.

We use the crossings to select representative couplings for a
separate comparison with fourth order adiabatic initial conditions.
In Fig.~\ref{fig:tensorPS-scalarPS-alphamin}, we set the adiabatic
data separately for each mass, as in the preceding subsection.
For $N_e=64.5$, the scalar power at $\alpha \approx 0.753$ and the tensor
power at $\alpha \approx 0.719$ are both substantially below their
respective endpoint spectra at the smallest wavenumbers shown.
The ordering changes with $k$, and the spectra approach the same
nearly scale invariant form at large $k$. These examples show
that intermediate couplings can reduce far infrared power, but they
do not establish that the chosen couplings minimize it throughout the rest of the wavenumbers.

We thus find that the same LQC bounce can leave substantially less
power in the far infrared at the end of inflation if the trace
coupling is changed. This does not show that the perturbations
remain small through the bounce or that their backreaction can
be neglected. Note that the observable effect concerns a different range of scales. Even the CMB quadrupole probes primordial wavenumbers much larger than
those used to locate the crossings. We now examine how departures
from scale invariance on these shorter wavelengths affect the
low CMB multipoles.

\section{Angular Power Spectra}
\label{sec:angularpowerspectra}
For a fixed wavelength today, a longer period of inflation corresponds
to a shorter physical wavelength at the bounce. Thus, even when the
curvature at the bounce is nearly the same, changing the duration of
inflation changes which part of the primordial spectra contributes to
the low CMB multipoles. Previous studies found reduced temperature power at large angular
scales in dressed metric LQC using a different prescription for
selecting the perturbation state
\cite{AshtekarGuptJeongSreenath:2020CMB,AshtekarGuptSreenath:2021CMB}.
A reduction at low multipoles has also been found in both the hybrid
and dressed metric approaches using the NO-AHD vacuum
\cite{GuillenEtAl:2026CMB}. Here we examine how the $T$-mode and $B$-mode angular power change when we vary the trace contribution to the mode
equation on the same bouncing background. We first estimate which wavelengths affected by the bounce can still
be probed by the CMB, and then examine the way varying the trace
contribution changes the angular power at low multipoles.

\subsection{Observable window}
\label{sec:observable-window}

Following Ref.~\cite{Li:2024lqc}, we match the scalar amplitude at the pivot for each spectrum, while keeping the background trajectory fixed as we vary the trace coupling at a given inflationary duration. Let $k$ be the wavenumber in our numerical normalization $a_B=1$, and $q$ the wavenumber in $\mathrm{Mpc}^{-1}$ in the convention in which the scale factor today is unity. The same physical mode must have the same ratio to the pivot in either normalization. Before finding the pivot, we average the 3000 numerical samples
in consecutive groups of ten, averaging both $k$ and the power in each group. For each pair $(N_e,\alpha)$, we determine $k_\star$ by matching the averaged scalar spectrum to $A_s$. The conversion is
\begin{equation}
 q=q_\star\frac{k}{k_\star},\qquad
 q_\star=0.05\,\mathrm{Mpc}^{-1}
 \label{eq:camb-wavenumber}
\end{equation}
for both the scalar and tensor spectra. At Hubble exit during inflation, $k_\star/a_B=(a_\star/a_B)H_\star$. Thus, even when $H_\star$ changes little, a change in expansion from the bounce to pivot exit can appreciably change the physical wavenumber of the pivot at the bounce.

To understand which scales are relevant, let us consider first the dressed metric tensor equation. At the bounce its mass is $-a_B^2\mathcal{R}_B/6$, where $\mathcal{R}_B=6\dot H_B$ with $\dot H_B=4\pi G(\rho_c+P_B)$ and $P_B\simeq\rho_c$ for our bounces. The wavenumber at which this term balances $k^2$ is therefore $a_B k_\mathcal{R}$, where
\begin{equation}
 k_\mathcal{R}=\sqrt{\mathcal{R}_B/6}\simeq\sqrt{8\pi G\rho_c}
       \simeq 3.21\,\ell_{\rm Pl}^{-1}.
 \label{eq:bounce-curvature-window}
\end{equation}
This gives a characteristic scale for the background, which need not be a threshold for excitation of the modes. Note that the tensor mass at the kinetic bounce expressed in terms of $k_{\mathcal{R}}$ is $s^{(T)}_{\alpha,B}/a_B^2\simeq (1-4\alpha)k_\mathcal{R}^2/3$, which vanishes for quarter coupling at that instant, but not during the entire evolution. Moreover, the scalar modes also feel the effective potential in their equation of motion.

Let us now consider a scale of order equal to the present Hubble radius. Its wavenumber is $q_H=H_0/c\simeq2.25\times10^{-4}\,\mathrm{Mpc}^{-1}$, or $k_H=k_\star q_H/q_\star$ in the numerical evolution. Conversely, $a_B k_\mathcal{R}$ is mapped to $q_\mathcal{R}=q_\star a_B k_\mathcal{R}/k_\star$. When $q_H<q_{\mathcal{R}}$, the interval between these scales gives an estimate of the window in which modes sensitive to the bounce curvature can be observed. We use
\begin{equation}
 \mathcal{Q}_w=\ln\!\left(\frac{q_R}{q_H}\right)
         =\ln\!\left(\frac{a_B k_R}{k_H}\right)
 \label{eq:log-window-width}
\end{equation}
to compare the different backgrounds. Using the numerical pivots at half coupling, we find that $q_\mathcal{R}$ is nearly seven times $q_H$ at $N_e=63$. At $N_e=65$, it has fallen to $2.11\times10^{-4}\,\mathrm{Mpc}^{-1}$, just below $q_H$, and $\mathcal{Q}_w\simeq-0.06$. The estimated window has therefore just closed at $N_e=65$. This does
not imply that the bounce imprint disappears; each multipole receives contributions from a range of wavenumbers, and the lowest multipoles can sample the transition to scale invariance at wavenumbers well above those used to locate the far infrared crossings. Thus, the bounce imprint simply fails to land within the right wavenumbers that can affect the low multipoles.

\begin{figure*}[htbp!]
    \centering
    \includegraphics[width=0.8\linewidth]{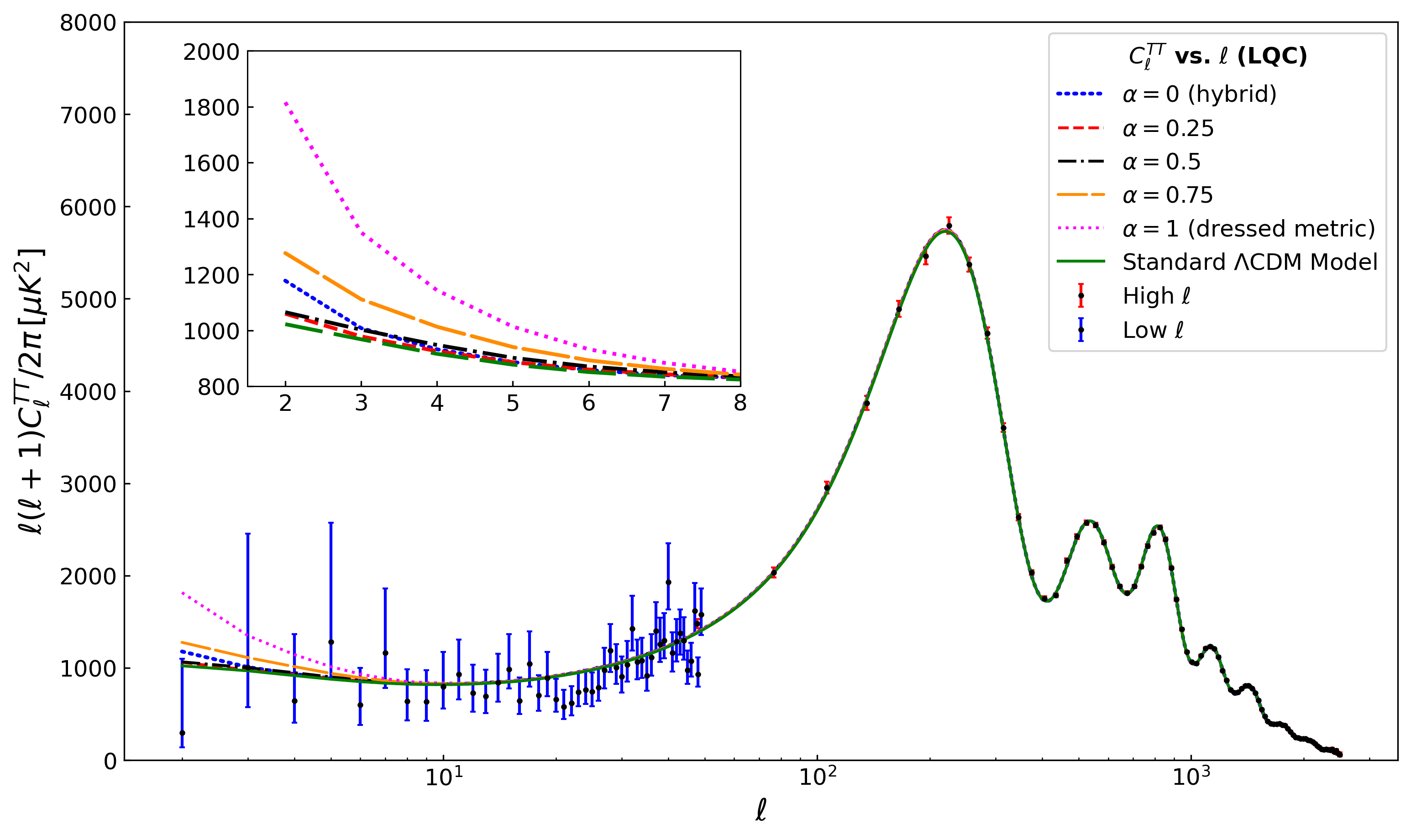}
    \captionsetup{justification=raggedright, singlelinecheck=false}
    \caption{\small The angular power spectrum for $C^{TT}_\ell$ predicted by the range $\alpha = 0,0.25,0.5,0.75,1$ for LQC with $N_e=64.5$. The fourth order adiabatic initial state is used for LQC. The black dots are the Planck 2018 temperature angular power spectrum, with blue and red error bars for low and large $\ell$s respectively. The green curve is the lensed $\Lambda$CDM temperature computed with scalar initial power only.}

    \label{fig:Ctt_LQC_FO_64.5Efolds}
\end{figure*}

\begin{figure*}[htbp!]
    \centering
    \includegraphics[width=0.8\linewidth]{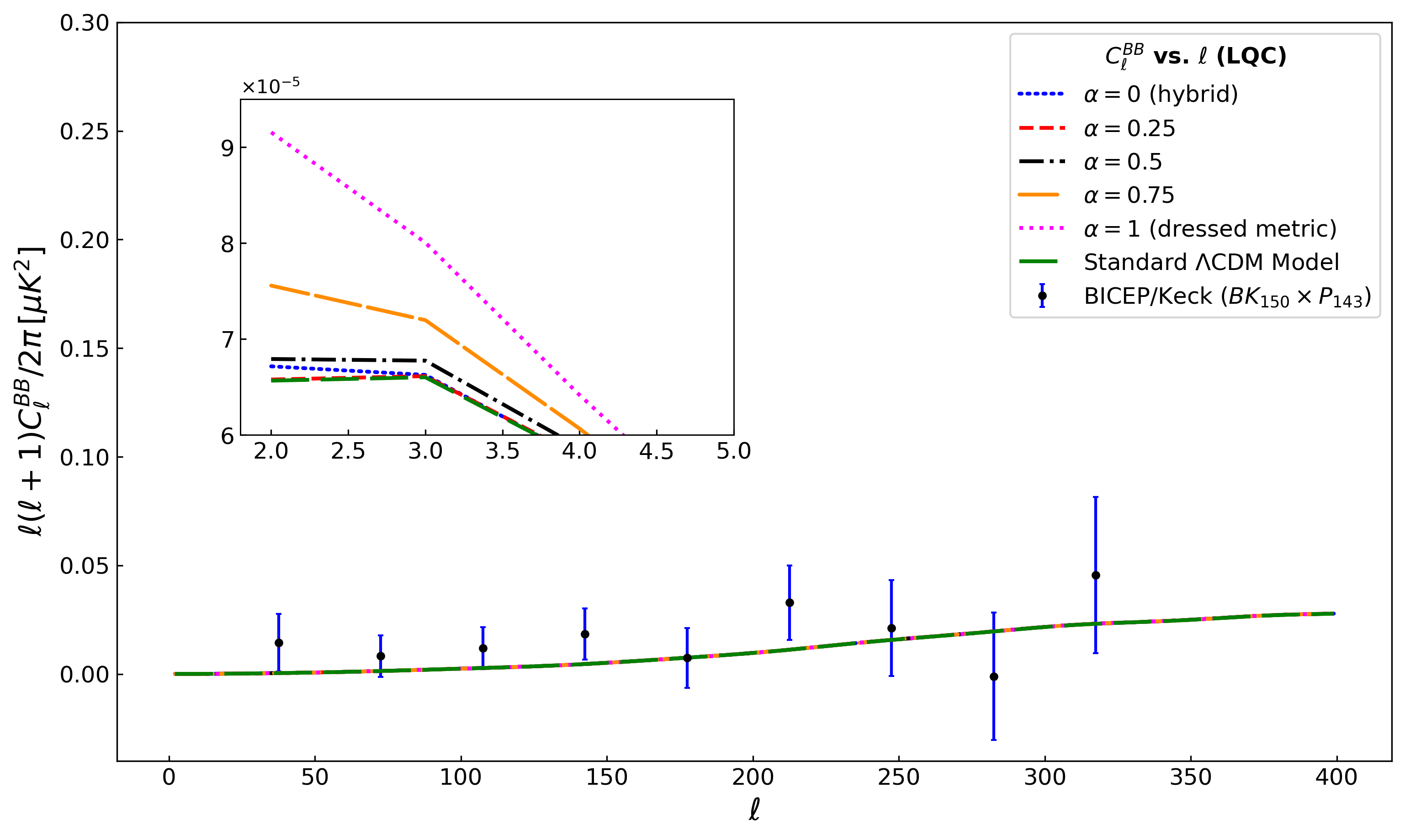}
    \captionsetup{justification=raggedright, singlelinecheck=false}
    \caption{\small The angular power spectrum for $C^{BB}_\ell$ predicted by the range $\alpha = 0,0.25,0.5,0.75,1$ for LQC, with $N_e = 64.5$. The fourth order adiabatic initial state is used for LQC. The black dots here represent the BICEP/Keck 2018 BB angular power spectra, specifically for the bandpower $BK_{150}\times P_{143}$, with blue error bars for all multipoles. The green curve gives the total lensed $\Lambda$CDM+$r$ reference with $r=4.3\times10^{-3}$.}

    \label{fig:Cbb_LQC_FO_64.5Efolds}
\end{figure*}

\subsection{Comparison of different trace couplings}
We rescale the primordial spectra as described in Sec.~\ref{sec:observable-window} and use \textsc{CAMB}~\cite{LewisChallinorLasenby:2000CAMB} to compute the angular spectra. The temperature spectrum is sourced by scalar perturbations only, while the total lensed $BB$ spectrum includes both primordial tensors and $B$ modes generated by the lensing of scalar $E$ modes. We compute both spectra for $\alpha=0,0.25,0.5,0.75,1$ and compare them with the corresponding $\Lambda$CDM reference. The temperature data shown are from Planck 2018~\cite{Planck:2018PowerSpectra} and the $BB$ bandpowers are from BICEP/Keck 2018~\cite{BICEPKeck:2021BK18}.

We take $H_0=67.36\,\mathrm{km\,s^{-1}\,Mpc^{-1}}$, $\Omega_bh^2=0.02237$, $\Omega_ch^2=0.1200$, $\sum m_\nu=0.06\,\mathrm{eV}$, $\Omega_K=0$, and $\tau=0.0544$ in all runs. The reference scalar spectrum has $A_s=2.0989\times10^{-9}$ and $n_s=0.9649$. The lensed $BB$ reference uses $r=0.0043$.

Figures~\ref{fig:Ctt_LQC_FO_64.5Efolds} and \ref{fig:Cbb_LQC_FO_64.5Efolds} show the temperature and $B$-mode angular power spectra respectively. We specifically present results for $N_e = 64.5$ because upon increasing $N_e$ from 63 to 65, $N_e = 64.5$ is the first sampled duration at which the temperature quadrupoles evaluated for both quarter and half coupling are about four percent above the reference. Moreover, in this inflationary duration, the effects of the endpoint prescriptions are still visible, making it an apt choice to display the effects of varying the contribution coming from the quantum geometry fluid.

At large multipoles the curves are close to the reference, while at low multipoles the different trace couplings give different departures from it. At the quadrupole, maximum coupling gives the largest departure in both spectra. Focusing on the temperature spectrum, $\alpha\approx 1/4$ and $1/2$ give the smallest departures at $\ell=2$, with quarter coupling closer to the reference than half coupling. 

At large multipoles, the curves for all couplings are close to their respective references. However, at low multipoles the trace coupling makes a larger difference; in the temperature spectrum shown in Fig.~\ref{fig:Ctt_LQC_FO_64.5Efolds}, quarter and half coupling both give less power than the dressed metric prescription over $2\leq\ell\leq 8$. At the quadrupole, both also give less power than the hybrid prescription, and quarter coupling is closest to the reference. While the right panel of Fig.~\ref{fig:scalarPS-alpha:0,0.25,0.5,1-64.5Efoldings} does show that quarter coupling gives smaller excursions about the nearly scale invariant scalar power spectrum than half coupling, that alone cannot justify this ordering observed in the temperature angular power spectrum. That is because the quadrupole receives contributions from a range of primordial physical wavenumbers, not just a single one. Thus, we cannot pinpoint exactly which wavenumber affects which value of $\ell$.

For the total lensed $BB$ power spectra displayed in Fig.~\ref{fig:Cbb_LQC_FO_64.5Efolds}, quarter coupling again gives the quadrupole that is closest to the reference. In contrast to the $T$-mode power spectrum, the hybrid result is closer to the reference than half coupling. Here too, the ordering cannot be inferred from the primordial tensor spectrum alone, not only because of the lack of a one-to-one correspondence between wavenumber and multipole, but also because total lensed $BB$ includes the lensing contribution from scalar perturbations.

\begin{table*}[htbp!]
\centering
\renewcommand{\arraystretch}{1.5}
\begin{tabular}{|w{c}{1.5cm}w{c}{2cm}|w{c}{2cm}|w{c}{2cm}|w{c}{2cm}|w{c}{2cm}|}
\hline
\multicolumn{1}{|c|}{} & \multicolumn{3}{c}{}$C^{\text{TT}}_2/C^{\text{TT,SM}}_{2}$ & \multicolumn{2}{c|}{} \\
\hline
  \multicolumn{1}{|c|}{$N_e$} & $\alpha = 0$ & $\alpha = 0.25$ & $\alpha = 0.5$ & $\alpha = 0.75$ & $\alpha = 1$\\
\hline
\multicolumn{1}{|c|}{63} & 69.4226 & 27.9726 & 3.53773 & 13.9414 & 87.1871 \\
\multicolumn{1}{|c|}{63.5} & 8.21855 & 3.85059 & 1.31300 & 3.07461 & 12.4807 \\
\multicolumn{1}{|c|}{64} & 1.76430 & 1.24738 & 1.08697 & 1.59801 & 3.16769 \\
\multicolumn{1}{|c|}{64.5} & 1.15215 & 1.03666 & 1.04183 & 1.24876 & 1.77648 \\
\multicolumn{1}{|c|}{65} & 1.03095 & 1.01387 & 1.04046 & 1.13697 & 1.34121 \\
\hline
\end{tabular}
\captionsetup{justification=raggedright, singlelinecheck=false}
\caption{\small Ratio of the scalar sourced temperature quadrupole to the
$\Lambda$CDM temperature reference quadrupole for each trace
coupling and inflationary duration. This has been computed specifically for $\ell = 2$ for various numbers of e-foldings, from $N_e = 63$ to $N_e = 65$.}
\label{tab:Ctt_ratio}
\end{table*}

\begin{table*}[htbp!]
\centering
\renewcommand{\arraystretch}{1.5}
\begin{tabular}{|w{c}{1.5cm}w{c}{2cm}|w{c}{2cm}|w{c}{2cm}|w{c}{2cm}|w{c}{2cm}|}
\hline
 \multicolumn{1}{|c|}{}& \multicolumn{3}{c}{}$C^{\text{BB}}_2/C^{\text{BB,SM}}_{2}$ & \multicolumn{2}{c|}{} \\
\hline
  \multicolumn{1}{|c|}{$N_e$} & $\alpha = 0$ & $\alpha = 0.25$ & $\alpha = 0.5$ & $\alpha = 0.75$ & $\alpha = 1$\\
\hline
\multicolumn{1}{|c|}{63} & 571.585 & 344.526 & 129.763 & 8.04699 & 78.0662\\
\multicolumn{1}{|c|}{63.5} & 1.44942 & 1.08254 & 1.05588 & 1.62948 & 3.15822 \\
\multicolumn{1}{|c|}{64} & 1.09735 & 1.00474 & 1.07738 & 1.42202 & 2.15990 \\
\multicolumn{1}{|c|}{64.5} & 1.02273 & 1.00176 & 1.03439 & 1.15096 & 1.39445 \\
\multicolumn{1}{|c|}{65} & 1.00359 & 0.998224 & 1.00584 & 1.03238 & 1.08782 \\
\hline
\end{tabular}
\captionsetup{justification=raggedright, singlelinecheck=false}
\caption{\small Ratio of the total lensed $BB$ quadrupole to the total lensed
$\Lambda$CDM+$r$ reference quadrupole for each trace coupling
and inflationary duration. The reference uses $r=0.0043$.
This has been computed specifically for $\ell = 2$ for various numbers of e-foldings, from $N_e = 63$ to $N_e = 65$.}
\label{tab:Cbb_ratio}
\end{table*}

\subsection{\texorpdfstring{Dependence on $N_e$}{Dependence on Ne}}

We now vary $N_e$ to see whether the ordering at $N_e=64.5$ holds
at other inflationary durations. Tables~\ref{tab:Ctt_ratio} and
\ref{tab:Cbb_ratio} give the ratios of the temperature and total
lensed $BB$ quadrupoles to their respective references for
$N_e=63$ to $65$. The largest departures occur at $N_e=63$, while the
ratios are generally closer to unity at larger $N_e$, although not
every ratio varies monotonically.

For the temperature quadrupole, $\alpha=1$ gives the largest ratio at every $N_e$ considered. At $N_e=63$, the dressed metric and hybrid quadrupoles are about $87.2$ and $69.4$ times the reference, respectively. In contrast, the ratio at half coupling is $3.54$. The quadrupole is therefore still above the reference, but the excess is substantially smaller than in either endpoint prescription. Half coupling also gives the smallest temperature quadrupole at $N_e=63.5$ and $64$. At $N_e=64.5$ and $65$, quarter coupling is closest to the reference. Thus the tendency of quarter and half coupling to give smaller temperature quadrupoles persists over the range considered, but their relative ordering changes with $N_e$.

The ordering is different for total lensed $B$-modes. In particular, at $N_e=63$ the largest quadrupole is obtained at zero coupling and the smallest at three-quarter coupling. Both quarter and half coupling give much larger ratios than three-quarter coupling at this duration, even though they give comparatively small ratios in temperature. The two tables therefore do not single out the same trace coupling, even on the same background.

The smaller deviations at $N_e=65$ are consistent with the narrowing
of the estimated observable window. Nevertheless, the dressed metric
temperature quadrupole is still about $34\%$ above the reference.
The greatest reduction relative to the two endpoints occurs at
$N_e=63$. We use that case to test whether the lower quadrupole at
half coupling survives when the pivot and the incoming data are held
fixed.

\subsection{Fixed pivot and fixed incoming data}
\label{sec:fixed-pivot-data}

The comparisons above use the same background at a given $N_e$, but varying the trace coupling changes more than the mass in the mode equation. For one, the scalar amplitude matching can give a different pivot mode for each coupling. Additionally, the fourth order adiabatic prescription can also give different initial modes because the frequency used to set the initial data depends on the mass. We examine these two effects at $N_e=63$, where the temperature quadrupoles differ the most.

In the first comparison, we use the pivot of the half coupling run for all values of $\alpha$. This gives the same conversion from $k$ to $q$ in every run, while retaining the original adiabatic initial data for each coupling. In the second comparison,
we keep this common pivot and also use the initial mode and its derivative from the half coupling run for every $\alpha$, separately for scalars and tensors. Thus the background, the incoming perturbations, and the conversion from $k$ to $q$ are
all fixed. Only the trace contribution to the mass used in the subsequent evolution is varied.

Half coupling gives the smallest temperature quadrupole among the couplings tested when the pivot is fixed and each mass retains its own adiabatic initial data. It remains the smallest when the incoming mode and its derivative are also held fixed.
In particular, with the pivot mode, initial state and its derivative fixed at $\alpha \approx 1/2$ for scalars, the ratio $C^{\text{TT}}_{2}/C^{\text{TT,SM}}_{2}$ for hybrid, half coupling and dressed metric effective masses are 68.68, 3.54 and 85.66 respectively, up to two decimal places.
Thus, changing only the trace contribution to the mass during evolution on the same bouncing background is sufficient to reduce the temperature
quadrupole below both endpoint predictions for these incoming data. 
Note that deep in the contracting branch, where we set the
incoming modes and their derivatives, the quantum geometry trace
contribution is small and the masses for different couplings are
close within each sector. The fixed data comparison shows that
changing the trace contribution during the subsequent evolution
can reduce the temperature quadrupole, but it does not identify
which primordial wavenumbers account for the reduction. In both
controls, $\alpha=0.75$ gives the smallest total lensed $BB$
quadrupole among the couplings tested, as it does
at $N_e=63$ in Table~\ref{tab:Cbb_ratio}, where the pivot and the
adiabatic initial data are determined separately for each coupling.

\section{Discussion}
\label{sec:discussion}

In this manuscript, we have shown that the effective
masses in the dressed metric and hybrid approaches differ on the same
bouncing background by a term proportional to the trace of an
effective quantum geometry fluid. This fluid accounts for the quantum
corrections to the homogeneous equations without introducing another
species of matter. The hybrid mass omits the explicit trace
contribution, but not the quantum corrections to the background on
which it is evaluated. We used this distinction to vary the trace
contribution captured by $\alpha$ without changing the background. Zero coupling gives
the hybrid mass, while unit coupling gives the dressed metric mass.
The scalar mass differs from the tensor mass by the common term
$\mathfrak{U}$, which depends on the potential driving inflation
and is held fixed as we vary $\alpha$.

At each instant the mass at intermediate coupling lies between the
two endpoint masses, but the power at the end of inflation need not
lie between the endpoint spectra. At the longest wavelengths in our calculation, corresponding to the far infrared range $10^{-5}\lesssim k\lesssim 10^{-4}$, we isolate the effect of the mass on the evolution by holding the incoming data fixed. We locate the crossings only in this range, at wavenumbers too small to contribute appreciably even to the lowest CMB multipoles. For each background wavenumber and sector, we take the incoming mode and its derivative from the fourth order adiabatic prescription at $\alpha=1$ and hold both fixed as we evolve the full mode equations at nonzero value of $k$, varying only the trace contribution to the mass. At the end of inflation we form the ratio $\mathcal{S}_k^{(X)}(\alpha)$ of the evolved mode to the dressed metric mode evolved from the same data. We denote by
$\alpha_{\rm cr}$ the value of the coupling at which the real part of
this ratio changes sign as we vary $\alpha$ at fixed $k$. We find that
the crossing shifts to larger $\alpha$ as $k$ increases, with a much
larger shift for scalars than for tensors. In particular, $\alpha_{\text{cr}}\approx 0.718-0.719$ for tensors, while for scalars it drastically increases from $\alpha_{\text{cr}} \approx 0.753$ to $\alpha_{\text{cr}} \approx 0.98$.

Note that the power ratio relative to dressed metric in this comparison is 
$|\mathcal{S}_k^{(X)}(\alpha)|^2$. At the crossing, it is given by the
square of the imaginary part, which need not vanish and can itself vary
with $\alpha$, so the crossing does not in general locate a minimum of
the power. We used the crossings to select representative couplings for a separate calculation of the far infrared power spectra, this time applying the fourth order adiabatic prescription separately by each mass. The masses within each sector are very close deep in the contracting branch, but the incoming data in this comparison need not be identical. For the smallest wavenumbers shown, the scalar power at $\alpha\approx0.753$ and the tensor power at $\alpha\approx 0.719$ are substantially below their respective endpoint spectra. 
It should be noted that this reduction is found at the end of inflation and does not show that the perturbations remained small enough through the bounce
to neglect backreaction.

At the shorter wavelengths relevant to the lowest CMB multipoles, the trace coupling changes how the primordial spectra approach scale invariance. We find that at $\alpha \approx 1/2$, the upper envelope of the scalar spectrum is lowered in the amplified $k$ regime. At $\alpha \approx 1/4$, the power spectrum shows smaller variations about the nearly scale-invariant level over parts of the intermediate $k$ regime. The tensor spectra also show smaller oscillations over parts of this range for the same approximate coupling values,
without a uniform decrease in power. For the Starobinsky backgrounds studied here, the observable window narrows rapidly over the two e-folds from $N_e=63$ to $N_e=65$. By $N_e=65$, the estimated window has just closed, with most of the wavelengths strongly affected by quantum geometry stretched beyond
observable scales. We show the angular spectra at $N_e=64.5$ because,
as $N_e$ increases, this is the first sampled duration at which the
temperature quadrupoles at both quarter and half coupling are about 
four percent above the reference and the differences from the endpoint
prescriptions are still visible. At this duration, quarter and half
coupling both give less temperature power than the dressed metric
prescription over $2\leq\ell\leq 8$. Furthermore, at the quadrupole, both also give
less power than the hybrid prescription. The quadrupole receives
contributions from a range of primordial wavenumbers, so this
comparison does not isolate which parts of the scalar spectrum account
for the reduction.

How much of this transition lies inside the observable window depends on the duration of inflation, since a fixed physical wavelength at the bounce is stretched to a larger scale today when inflation lasts longer. More of the affected range then lies beyond the observable window, which helps explain why the
angular spectra generally approach their references. At every
tabulated duration between $N_e=63$ and $65$, either quarter or
half coupling gives the smallest temperature quadrupole among the
couplings shown, although their relative ordering changes. The
total lensed $BB$ quadrupole need not be smallest at the same
coupling. At $N_e=63$, where the temperature excess at both
endpoints is largest, even the smallest temperature quadrupole
remains well above the reference.

The large excess at $N_e=63$ gives a clear test of whether
changing the trace contribution alone can reduce the temperature
quadrupole. With the pivot and the adiabatic data determined
separately for each mass, the quadrupole at half coupling is more
than an order of magnitude smaller than at either endpoint.
Holding the pivot mode fixed while still setting the adiabatic data
separately for each mass leaves that ordering unchanged. It turns out that half coupling still gives a smaller temperature
quadrupole than either endpoint when the background, pivot, incoming
mode and its derivative are all held fixed. In this comparison,
changing only the trace contribution to the scalar mass is enough
to reduce the quadrupole.

We also explored values of $\alpha$ outside the range $[0,1]$, but find that our results did not change; i.e. both quarter and half couplings resulted in the most significant reduction in angular power in both the $T$-mode and $B$-mode spectra. Despite this, it must be emphasized that the quarter and half couplings reported here are approximate values. Determining a more precise value of $\alpha$ that aligns best with the predicted temperature and polarization spectra requires a likelihood analysis. It must also be noted that these results do not change with the other of adiabatic initial state. In particular, our findings remain the same even with the zeroth and second order adiabatic initial states.

It will be interesting to investigate how the reduction in power changes with the inflationary potential and the incoming state. Even though the bounce is kinetic dominated, a different potential can shift the observable window and
change the scalar evolution through $\mathfrak{U}$. It will be also interesting to understand whether different choices of states can change the ordering among couplings. 

The dressed metric and hybrid prescriptions bound the instantaneous
masses in the family considered here, but they do not bound the
power that results from the evolution. In particular, half coupling
gives a smaller temperature quadrupole than either prescription
even when the background, pivot and incoming data are held fixed.
This opens a new window for exploring quantizations beyond the
dressed metric and hybrid approaches in which perturbations respond
differently to the quantum geometry of the same bounce. An open
question is whether a coupling near $\alpha\approx1/4$ or $\alpha\approx1/2$
can emerge from such a quantization rather than being put in by
interpolating between the two masses. The homogeneous constraint
does not by itself determine how to regularize the curvature terms
that enter at quadratic order in the perturbations. One way to
address this would be to extend the loop regularization to the
inhomogeneous constraints and derive the gauge invariant scalar
and tensor equations, while requiring that the constraints remain
consistent and recover the classical limit. Comparing the resulting
masses in the same canonical variables would show whether the quantum
geometry trace appears and whether its coefficient is constant or
differs between the two sectors. It will be interesting to see
whether a coupling derived in this way gives a similar reduction
in power at the lowest CMB multipoles.

\begin{acknowledgments}
We are grateful to Bao-Fei Li and Meysam Motaharfar for valuable discussions. This work is supported by NSF grant PHY-2409543.
\end{acknowledgments}
\FloatBarrier
\bibliography{lqc_tensor}

\end{document}